\documentclass[journal]{IEEEtran}
\usepackage{microtype}
\usepackage{cite}
\usepackage{amsmath,amssymb,amsfonts}
\usepackage{bm}
\usepackage{algorithm}
\usepackage{algorithmic}
\usepackage{graphicx}
\usepackage{subfig}
\usepackage{textcomp}
\usepackage{xcolor}
\usepackage{amsthm}
\usepackage{enumitem}
\usepackage{booktabs}
\newtheorem{theorem}{Theorem}
\newtheorem{lemma}{Lemma}
\newtheorem{proposition}{Proposition}
\newtheorem{remark}{Remark}
\newtheorem{corollary}{Corollary}
\newtheorem{definition}{Definition}  
\newtheorem{example}{Example}

\def\BibTeX{{\rm B\kern-.05em{\sc i\kern-.025em b}\kern-.08em
T\kern-.1667em\lower.7ex\hbox{E}\kern-.125emX}}

\begin{document}

\title{Hardware-Efficient Secure Hybrid Beamforming in Cell-Free mmWave Massive MIMO}

\author{Mohammed~A.~Abbas,~\IEEEmembership{Member,~IEEE},
Nor~Muzlifah~Mahyuddin,~\IEEEmembership{Member,~IEEE},
and Aqiel~N.~Almamori,~\IEEEmembership{Member,~IEEE}
\thanks{Mohammed A. Abbas and Nor Muzlifah Mahyuddin are with the School of Electrical and Electronic Engineering, Universiti Sains Malaysia, Penang, Malaysia (e-mail: mohammed.adil@student.usm.my; eemnmuzlifah@usm.my).}
\thanks{Aqiel N. Almamori is with the Department of Electronic and Communications Engineering, University of Baghdad, Baghdad, Iraq (e-mail: a.eced@coeng.uobaghdad.edu.iq).}
}

\markboth{IEEE Transactions on Information Forensics and Security}
{Abbas \MakeLowercase{\textit{et al.}}: Hardware-Efficient Secure Hybrid Beamforming in Cell-Free mmWave Massive MIMO}

\maketitle

\begin{abstract}
This paper proposes a comprehensive framework for secure physical layer communications in cell-free millimeter-wave massive MIMO systems with practical hybrid beamforming hardware. 
Existing secure wireless architectures assume either fully-digital precoding with prohibitive hardware costs, where the number of radio frequency chains equals the number of transmit antennas, rendering 
systems expensive and power-hungry, or cellular topologies without distributed cooperation, making millimeter-wave cell-free security infeasible. 

We resolve this fundamental barrier through generalized eigenvalue decomposition based analog beamforming that explicitly maximizes user-to-eavesdropper channel power ratio in the radio frequency domain, eliminating dependence on excessive digital processing. 
With only $N_{\mathrm{RF}} = K + 2$ RF chains, the hybrid architecture attains 
95 to 99\% of fully-digital security performance while reducing 
hardware by up to 90.6\%. Across $K = 4$ to 12 users with $N_{\mathrm{RF}} = K + 4$, hardware reduction ranges from 75 to 87.5\%. 

Adaptive AN allocation is negligible ($\leq 7$\%) against independent eavesdroppers but essential (15--20\%) against colluding MMSE-capable adversaries at medium-to-high SNR, suppressing eavesdropper rates by up to 50--70\%. Optimized allocation achieves consistent improvement over fixed AN assignment. Three-bit phase shifters achieve 95--98\%  of infinite-resolution performance, and 8 to 12 millisecond execution time enables 
real-time operation.
Simulations validate practical deployability for 5G-Advanced and 6G systems.
\end{abstract}

\vspace{-2.5mm}
\section{Introduction}
\label{sec:introduction}
Due to the proliferation of wireless devices and the explosive growth in wireless data traffic,  next-generation networks require delivering extreme data rates, massive connectivity, and ubiquitous coverage.
Millimeter-wave (mmWave) communication has emerged as an essential key enabler for fifth-generation (5G) and beyond, offering multi-gigahertz bandwidths in the 24--100~GHz spectrum~\cite{rappaport2013millimeter, boccardi2014five}. However, mmWave signals encounter significant propagation challenges including high path loss, blockage sensitivity, and limited diffraction, which necessitates a highly directional transmission with large antenna arrays and sophisticated beamforming~\cite{roh2014millimeter, rappaport2017overview}.

Cell-free massive multiple-input multiple-output (MIMO) has evolved as a revolutionary architecture that eliminates traditional cell boundaries by utilizing  numerous geographically distributed access points (APs) that cooperatively serve users~\cite{ngo2017cell, interdonato2019ubiquitous}.
This distributed approach provides 
macro-diversity, spatial multiplexing, 
interference mitigation, and energy 
efficiency~\cite{chen2023energy, buzzi2019user}.

Although massive MIMO theory typically presumes  fully-digital architectures with a particular dedicated radio frequency (RF) chain per antenna element, implementing such systems at mmWave frequencies is excessively expensive and power-hungry. 
Each RF chain is composed of expensive components such as mixers, filters, and converters, with power consumption scaling linearly with chain count~\cite{rangan2014millimeter, rusek2012scaling}. For example, a base station with $N_t=64$ antennas requires 64 complete RF chains, resulting in prohibitive hardware costs 
and power consumption~\cite{heath2016overview}.

Hybrid beamforming addresses these limitations 
by splitting processing between an analog RF 
precoder with low-cost phase shifters and a 
digital baseband precoder with 
$N_{\mathrm{RF}} \ll N_t$ RF 
chains~\cite{sohrabi2016hybrid,yu2016alternating}, 
imposing constant modulus and finite phase 
resolution constraints (typically 2--4 
bits)~\cite{mendez2016hybrid,heath2016overview}.

Recent works have investigated hybrid beamforming in cell-free mmWave systems, focusing on wideband beam squint~\cite{femenias2021wideband}, subarray configurations~\cite{kamiwatari2025impact}, RF-chain-wise clustering~\cite{kamiwatari2024rf}, and energy-efficient RF chain activation~\cite{zheng2023energy, nguyen2022hybrid,saad2024energy}. However, these works focus exclusively on spectral efficiency and energy consumption, overlooking the critical dimension of \textit{physical layer security}.

As wireless networks increasingly transport 
sensitive information from financial transactions 
to healthcare data, transmission security is 
paramount. Physical Layer Security (PLS) offers 
a complementary paradigm to conventional 
cryptography~\cite{stallings1995network} that 
exploits the inherent randomness and unique 
characteristics of wireless channels to achieve 
information-theoretic security without 
computational assumptions~\cite{wyner1975wire, 
abbas2017survey, abbas2019secure}.

Multi-antenna systems enhance PLS through 
beamforming optimization~\cite{khisti2010secure, 
oggier2011secrecy, abbas2025enhanced}, artificial 
noise (AN) injection~\cite{goel2008guaranteeing}, 
and cooperative 
transmission~\cite{dong2009improving}.
Recent research has commenced exploring PLS in cell-free massive MIMO~\cite{tubail2023physical}, demonstrating unique security advantages: non-serving APs can inject AN, user-centric clustering can be optimized for secrecy enhancement, and inherent spatial diversity provides robustness against eavesdropping. However, existing works on secure cell-free systems assume fully-digital beamforming with unlimited RF chains and do not account for the practical hardware constraints imposed by hybrid architectures at mmWave frequencies.

\vspace{-2.5mm}
\subsection{Research Gap and Motivation}
\label{subsec:research_gap}

Despite rich literature on cell-free massive MIMO, mmWave hybrid beamforming, and physical layer security, a critical gap exists at their intersection:

\begin{itemize}[leftmargin=*]
    \item \textbf{Cell-free mmWave with hybrid beamforming}~\cite{kamiwatari2025impact, kamiwatari2024rf, zheng2023energy} addresses practical hardware constraints (limited RF chains, constant-modulus phase shifters, finite resolution, energy efficiency) and mmWave channel characteristics (sparse angular domain, clustered propagation), but optimizes only for spectral or energy efficiency without considering eavesdropping threats.
    
    \item \textbf{Physical layer security for cell-free systems}~\cite{tubail2023physical} incorporates AN injection, secrecy-aware clustering, and eavesdropper suppression, but assumes fully-digital precoding with $N_{\mathrm{RF}} = N_t$ (no hardware constraints) and employs generic rich-scattering models rather than exploiting mmWave sparsity.
    
    \item \textbf{Secure hybrid beamforming}~\cite{tian2019secure, tian2024secure} handles constant-modulus and quantization constraints for security applications, but focuses on cellular scenarios without exploiting distributed, user-centric cooperation inherent to cell-free architectures.
\end{itemize}

Table~\ref{tab:literature_comparison} positions our work within the existing literature landscape.

\setlength{\tabcolsep}{2.8pt} 
\begin{table}[t]
\centering
\caption{Comparison with Related Works on Secure Wireless Systems}
\label{tab:literature_comparison}
\begin{tabular}{@{}lccccccc@{}}
\toprule
\textbf{Reference} & \textbf{Cell} & \textbf{mm} & \textbf{Hybrid} & \textbf{Phase} & \textbf{PLS} & \textbf{Opt.} & \textbf{GEVD} \\
\textbf{} & \textbf{-Free} & \textbf{Wave} & \textbf{BF} & \textbf{Quant.} & \textbf{} & \textbf{AN} & \textbf{} \\
\midrule
Tubail et al.~\cite{tubail2023physical} & \checkmark & \texttimes & \texttimes & \texttimes & \checkmark & \texttimes & \texttimes \\
Jiang et al.~\cite{jiang2023secrecy} & \checkmark & \texttimes & \texttimes & \texttimes & \checkmark & \texttimes & \texttimes \\
Kamiwatari et al.~\cite{kamiwatari2024rf} & \checkmark & \checkmark & \checkmark & \texttimes & \texttimes & \texttimes & \texttimes \\
Zheng et al.~\cite{zheng2023energy} & \checkmark & \checkmark & \checkmark & \texttimes & \texttimes & \texttimes & \texttimes \\
Nguyen et al.~\cite{nguyen2022hybrid} & \checkmark & \checkmark & \checkmark & \texttimes & \texttimes & \texttimes & \texttimes \\
Tian et al.~\cite{tian2019secure} & \texttimes & \checkmark & \checkmark & \checkmark & \checkmark & \texttimes & \texttimes \\
Tian et al.~\cite{tian2024secure} & \texttimes & \texttimes & \checkmark & \checkmark & \checkmark & \texttimes & \texttimes \\
\midrule
\textbf{This Work} & \checkmark & \checkmark & \checkmark & \checkmark & \checkmark & \checkmark & \checkmark \\
\bottomrule
\end{tabular}
\end{table}

\textbf{Quantitative Gap:} Cell-free hybrid 
beamforming~\cite{kamiwatari2024rf,zheng2023energy} 
achieves 85--95\% spectral efficiency without 
security; secure cell-free~\cite{tubail2023physical} 
assumes $N_{\mathrm{RF}}=N_t$ missing phase shifter 
constraints that limit performance by 
15--30\%~\cite{sohrabi2016hybrid}; hybrid secure 
beamforming~\cite{tian2019secure,tian2024secure} 
addresses hardware but sacrifices 8--12~dB 
cell-free macro-diversity~\cite{ngo2017cell}. 
This intersection remains unexplored, representing 
a critical gap for 6G systems demanding simultaneous 
coverage, bandwidth, and security.

This paper fills this gap through 
secrecy-aware analog beamforming via 
generalized eigenvalue decomposition (GEVD), 
demonstrating that $N_{\mathrm{RF}} \ll N_t$ 
achieves near-parity with fully-digital 
security baselines.

\vspace{-2.5mm}
\subsection{Contributions}
\label{subsec:contributions}

This paper makes the following contributions:

\begin{enumerate}[leftmargin=*]

\item \textbf{Integrated Secure Cell-Free mmWave 
Hybrid Framework:} 
We develop the first framework jointly addressing 
cell-free massive MIMO, 28~GHz Saleh-Valenzuela 
propagation, hardware-constrained hybrid beamforming 
($N_b$-bit phase shifters, $N_{\mathrm{RF}} \ll N_t$), 
and physical layer security against independent 
and colluding MMSE eavesdroppers.

\item \textbf{GEVD-Based Analog Beamforming:} 
Through GEVD explicitly maximizing 
user-to-eavesdropper channel power ratio in the 
analog domain, we demonstrate that 
$N_{\mathrm{RF}}=K+2$ RF chains achieve 95--99\% 
of fully-digital security performance with up to
90.6\% hardware reduction; formal 
characterization of the optimal tradeoff 
remains open.

\item \textbf{Theoretical Performance Upper Bound:} 
Assuming perfect knowledge of $\{\mathbf{H}_m\}$ 
and $\{\mathbf{G}_m\}$ at the CPU establishes a 
theoretical upper bound. Quantifying degradation 
under imperfect eavesdropper CSI remains an 
important open problem.

\item \textbf{Practical Algorithm with Provable 
Guarantees:} 
We decompose the NP-hard problem 
($\mathcal{O}(10^{5564})$ exhaustive complexity) 
into tractable two-level optimization with GEVD 
analog beamforming 
(Proposition~\ref{prop:gevd_optimal}), 
two-stage SVD AN 
(Proposition~\ref{prop:null_space_guarantee}), 
and secrecy-aware clustering, achieving 
$\mathcal{O}(10^7)$ FLOPs.

\end{enumerate}
\vspace{-2.5mm}
\subsection{Paper Organization}
Sections~\ref{sec:system_model}--\ref{sec:problem_formulation} 
present the system model and problem formulation. 
Section~\ref{sec:proposed_algorithm} details the 
proposed algorithm, Section~\ref{sec:results} 
provides simulation results, and 
Section~\ref{sec:conclusion} concludes the paper.

\textbf{Notation:} Boldface lowercase letters denote vectors (e.g., $\mathbf{h}$), boldface uppercase letters denote matrices (e.g., $\mathbf{H}$), and calligraphic letters denote sets (e.g., $\mathcal{Q}$). The operators $(\cdot)^{\mathrm{T}}$, $(\cdot)^{\mathrm{H}}$, and $(\cdot)^{-1}$ denote transpose, Hermitian transpose, and matrix inverse. $\|\mathbf{x}\|$ and $\|\mathbf{X}\|_{\mathrm{F}}$ denote Euclidean and Frobenius norms. $\mathbb{E}[\cdot]$ denotes expectation, $\mathcal{CN}(\mu, \sigma^2)$ denotes circularly-symmetric complex Gaussian distribution, and $\mathbf{I}_N$ denotes the $N \times N$ identity matrix. 

\section{System Model}
\label{sec:system_model}

\begin{figure}[t]
\centering
\includegraphics[width=\linewidth]{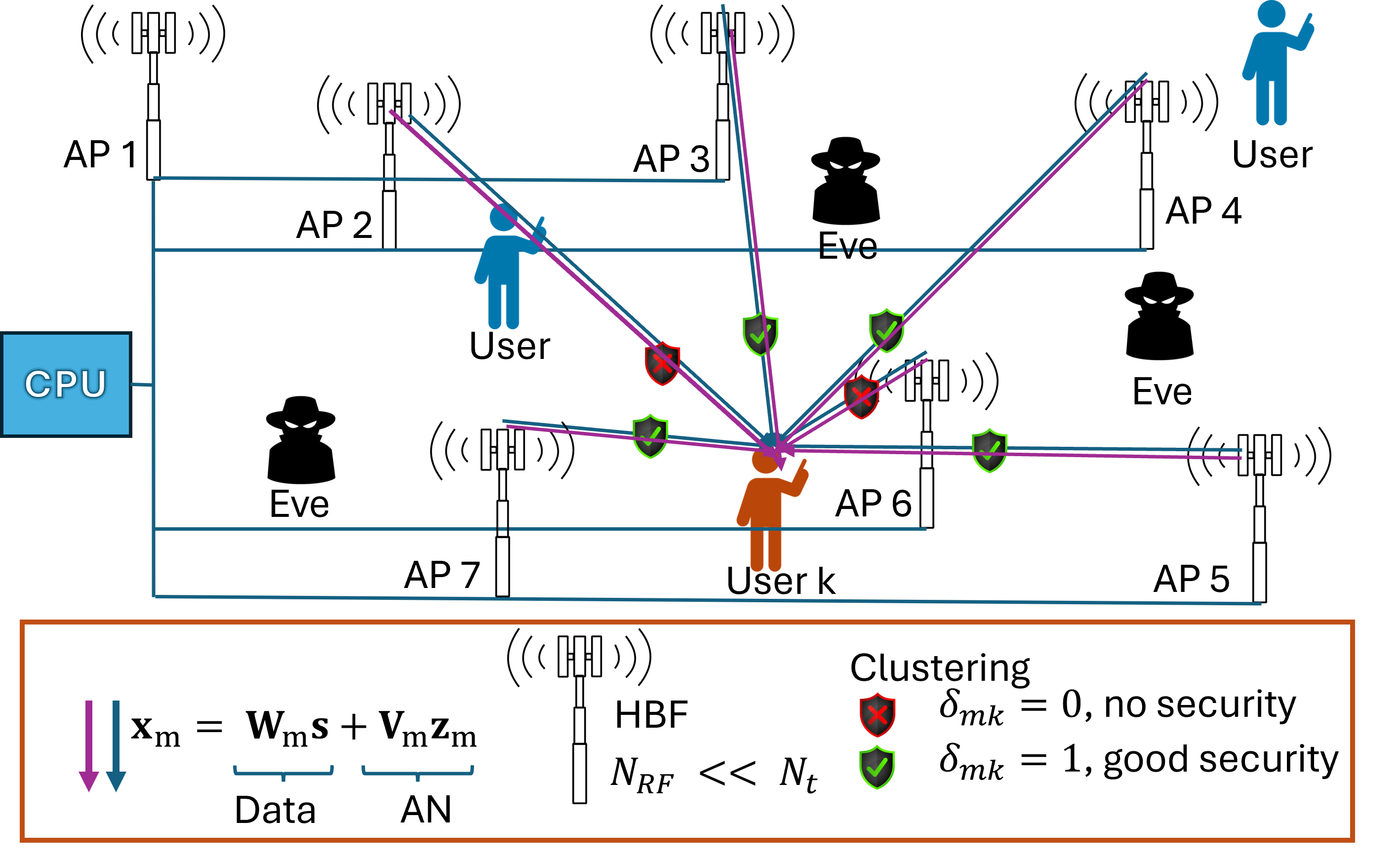}
\caption{System model}
\label{fig:sm}
\end{figure}

\subsection{Network Architecture and Hybrid Beamforming}
\label{subsec:architecture}

\subsubsection{System Configuration}
As shown in Fig.~\ref{fig:sm}, we consider a 
cell-free massive MIMO system at $f_c = 28$~GHz 
comprising $M$ distributed APs, $K$ single-antenna 
users, and $E$ single-antenna passive eavesdroppers. 
Each AP has $N_t$ ULA antennas with half-wavelength 
spacing $d = \lambda/2 \approx 5.36$~mm, connected 
to a CPU via fronthaul links. The system operates 
in TDD mode with perfect knowledge of 
$\{\mathbf{H}_m\}_{m=1}^M$ and 
$\{\mathbf{G}_m\}_{m=1}^M$ at the 
CPU.\footnote{The perfect CSI assumption renders 
a theoretical performance upper bound for the 
considered system \cite{khisti2010secure, oggier2011secrecy}.} User CSI is obtained via TDD 
reciprocity~\cite{bjornson2017massive}. 
Eavesdropper CSI may be acquired through pilot 
contamination detection, where eavesdroppers reveal 
their presence during uplink 
training~\cite{zhou2012pilot,tugnait2018pilot}, 
or ISAC sensing where radar-like functionalities 
track potential 
threats~\cite{liu2022integrated,su2024sensing}.

\subsubsection{Hybrid Beamforming Architecture}

\begin{definition}The structure of Hybrid beamforming at AP $m$
\label{def:hybrid_structure}
comprises two cascaded stages: (i) $\mathbf{F}_{\mathrm{RF},m} \in \mathbb{C}^{N_t \times N_{\mathrm{RF}}}$: the analog RF precoder that is implemented using phase shifters at carrier frequency, and (ii)$\mathbf{F}_{\mathrm{BB},m} \in \mathbb{C}^{N_{\mathrm{RF}} \times K}$: the digital baseband precoder without constant modulus limits. The effective data precoder is given by:
\begin{equation}
\mathbf{W}_m = \mathbf{F}_{\mathrm{RF},m}\mathbf{F}_{\mathrm{BB},m} \in \mathbb{C}^{N_t \times K}.
\label{eq:hybrid_precoder}
\end{equation}
\end{definition}

The analog precoder $\mathbf{F}_{\mathrm{RF},m}$ 
elements have constant modulus, imposing 
fundamental hardware constraints addressed below.

\subsubsection{Phase Shifter Constraints}

Analog phase shifters induce two primary hardware limitations that differentiate hybrid from fully digital architectures:

\textbf{Constant Modulus:}
\begin{equation}
\begin{aligned}
|[\mathbf{F}_{\mathrm{RF},m}]_{n,r}|
&= \frac{1}{\sqrt{N_t}},\\
&\forall n\in\{1,\ldots,N_t\},
\,r\in\{1,\ldots,N_{\mathrm{RF}}\}.
\end{aligned}
\label{eq:constant_modulus}
\end{equation}

Phase shifters (varactor diodes, MEMS, liquid crystal) exhibit approximately constant insertion loss independent of phase state~\cite{heath2016overview}. The normalization $1/\sqrt{N_t}$ ensures $\|\mathbf{F}_{\mathrm{RF},m}\|_{\mathrm{F}}^2 = N_{\mathrm{RF}}$, providing equal power distribution across RF chains while preventing amplitude weighting that limits spatial filtering capability.

\textbf{Finite Phase Resolution:}
\begin{equation}
\angle[\mathbf{F}_{\mathrm{RF},m}]_{n,r} \in \mathcal{Q} = \left\{\frac{2\pi k}{2^{N_b}} : k = 0, 1, \ldots, 2^{N_b}-1\right\},
\label{eq:phase_quantization}
\end{equation}
where $N_b$ denotes phase shifter resolution in bits. Practical implementations use $N_b \in \{2, 3, 4\}$ bits that provide ($\{4, 8, 16\}$ phase states). Increasing $N_b$ improves beamforming accuracy but increases hardware complexity, insertion loss, and cost exponentially. We adopt $N_b = 3$ (8 levels), achieving near infinite-resolution performance~\cite{sohrabi2016hybrid, mendez2016hybrid} at reasonable complexity.

The complete hybrid beamforming constraint set is
\begin{equation}
\mathcal{F}_{\mathrm{RF}} = \left\{\mathbf{F}_{\mathrm{RF},m} \in \mathbb{C}^{N_t \times N_{\mathrm{RF}}} : \eqref{eq:constant_modulus}, \eqref{eq:phase_quantization} \text{ hold}\right\}.
\label{eq:feasible_set}
\end{equation}

\subsection{Millimeter-Wave Channel Model}
\label{subsec:channel_model}

Millimeter-wave propagation at 28~GHz exhibits fundamentally different characteristics from sub-6~GHz systems due to increased path loss, blockage sensitivity, and reduced scattering richness. We adopt the Saleh-Valenzuela clustered channel model~\cite{akdeniz2014millimeter,uwaechia2020comprehensive} to capture these phenomena.

\begin{definition} The channel vector between AP $m$ and user $k$ is
\begin{equation}
\mathbf{h}_{mk} = \sqrt{\frac{N_t \beta_{mk}}{N_{\mathrm{cl}}N_{\mathrm{ray}}}} \sum_{l=1}^{N_{\mathrm{cl}}} \sum_{i=1}^{N_{\mathrm{ray}}} \alpha_{l,i} \mathbf{a}_t(\theta_{l,i}^{\mathrm{AoD}}) \in \mathbb{C}^{N_t},
\label{eq:channel_model}
\end{equation}
where $N_{\mathrm{cl}} = 5$ is the number of scattering clusters, $N_{\mathrm{ray}} = 10$ is the rays per cluster, $\alpha_{l,i} \sim \mathcal{CN}(0, \sigma_l^2)$ is the complex gain of ray $i$ in cluster $l$ with exponential power decay $\sigma_l^2 = \exp(-0.3(l-1))$, $\theta_{l,i}^{\mathrm{AoD}} \sim \mathcal{U}[-\pi/3, \pi/3]$ is the angle of departure, $\beta_{mk}$ is the large-scale fading coefficient (path loss and shadowing), and $\mathbf{a}_t(\theta)$ is the transmit array response vector.
\end{definition}

The Saleh-Valenzuela model captures limited 
scattering ($N_{\mathrm{cl}} \cdot N_{\mathrm{ray}} 
= 50$ multipath components versus hundreds in 
sub-6~GHz Rayleigh fading), angular clustering, 
and exponential power decay~\cite{akdeniz2014millimeter}, 
resulting in rank-deficient channel matrices that 
enable effective dimensionality reduction via 
analog beamforming along dominant propagation 
directions.

For a uniform linear array with half-wavelength spacing, the array response vector is
\begin{equation}
\begin{split}
& \mathbf{a}_t(\theta) = \\ &\frac{1}{\sqrt{N_t}} \begin{bmatrix} 1 & e^{j\pi \sin\theta} & e^{j2\pi \sin\theta} & \cdots & e^{j(N_t-1)\pi \sin\theta} \end{bmatrix}^{\mathrm{T}} \in \mathbb{C}^{N_t}.
\label{eq:array_response}
\end{split}
\end{equation}

The array response satisfies 
$\|\mathbf{a}_t(\theta)\|^2 = 1$, and for 
orthogonal directions satisfying 
$|\sin\theta_1 - \sin\theta_2| \geq 1/N_t$, 
correlation decays to $\mathcal{O}(1/N_t)$, 
enabling a $N_t$-element ULA to distinguish 
$\mathcal{O}(N_t)$ spatial directions for 
effective user-eavesdropper separation.

Eavesdropper channels $\{\mathbf{g}_{em}\}_{e=1}^E$ follow identical structure~\eqref{eq:channel_model} with statistically independent realizations of cluster locations, ray angles, and complex gains, modeling realistic scenarios where eavesdroppers occupy different spatial locations. We aggregate channels as
\begin{align}
\mathbf{H}_m &= [\mathbf{h}_{m1}, \mathbf{h}_{m2}, \ldots, \mathbf{h}_{mK}]^{\mathrm{H}} \in \mathbb{C}^{K \times N_t}, \label{eq:user_channel_matrix}\\
\mathbf{G}_m &= [\mathbf{g}_{1m}, \mathbf{g}_{2m}, \ldots, \mathbf{g}_{Em}]^{\mathrm{H}} \in \mathbb{C}^{E \times N_t}. \label{eq:eve_channel_matrix}
\end{align}

\subsection{Signal Transmission Model}
\label{subsec:signal_model}

\subsubsection{Transmitted Signal Structure}
\begin{definition}The downlink signal transmitted from AP $m$ is
\label{def:transmitted_signal}
\begin{equation}
\mathbf{x}_m = \underbrace{\mathbf{W}_m \mathbf{s}}_{\text{data}} + \underbrace{\mathbf{V}_m \mathbf{z}_m}_{\text{AN}} \in \mathbb{C}^{N_t},
\label{eq:transmitted_signal}
\end{equation}
where $\mathbf{s} = [s_1, \ldots, s_K]^{\mathrm{T}} \in \mathbb{C}^K$ is the data symbol vector with $\mathbb{E}[\mathbf{s}\mathbf{s}^{\mathrm{H}}] = \mathbf{I}_K$, $\mathbf{W}_m = \mathbf{F}_{\mathrm{RF},m}\mathbf{F}_{\mathrm{BB},m}$ is the hybrid data beamformer, $\mathbf{V}_m \in \mathbb{C}^{N_t \times n_{\mathrm{AN}}}$ is the AN projection matrix with $n_{\mathrm{AN}} = \min(N_t-K, N_{\mathrm{RF}}-K)$ dimensions, and $\mathbf{z}_m \sim \mathcal{CN}(\mathbf{0}, \mathbf{I}_{n_{\mathrm{AN}}})$ is the AN symbol vector independent of $\mathbf{s}$, ensuring that both data and AN signals traverse the same analog phase shifter network.
\end{definition}

The AN subspace dimension is constrained by both physical antenna 
array size ($N_t - K$ available dimensions) and hybrid architecture 
bottleneck ($N_{\mathrm{RF}} - K$ dimensions):
\begin{equation}
n_{\mathrm{AN}} = \min(N_t - K, N_{\mathrm{RF}} - K).
\end{equation}
Under the hybrid architecture assumption $N_{\mathrm{RF}} \ll N_t$, 
this reduces to $n_{\mathrm{AN}} = N_{\mathrm{RF}} - K$, which is 
used throughout the algorithm design. For typical parameters 
$N_t = 64$, $N_{\mathrm{RF}} = 8$, $K = 4$, we have 
$n_{\mathrm{AN}} = 4$, indicating that the hybrid RF limitation, 
not the antenna array, determines the achievable security enhancement.
\subsubsection{Adaptive Power Allocation}

Unlike prior works that use a fixed AN power allocation~\cite{tubail2023physical}, this work treats power split as an optimization variable.

\begin{definition}
\label{def:power_budget}
The total network power budget $P_{\mathrm{total}} = MP_{\max}$ is split between data and AN via allocation parameter $\rho \in [0, 0.5]$:
\begin{align}
P_{\mathrm{data}}(\rho) &= (1-\rho)MP_{\max}, \label{eq:total_data_power}\\
P_{\mathrm{AN}}(\rho) &= \rho MP_{\max}, \label{eq:total_an_power}
\end{align}
with per-AP power constraints
\begin{align}
\|\mathbf{W}_m\|_{\mathrm{F}}^2 &= (1-\rho)P_{\max}, \quad \forall m, \label{eq:data_power_constraint}\\
\|\mathbf{V}_m\|_{\mathrm{F}}^2 &= \rho P_{\max}, \quad \forall m. \label{eq:an_power_constraint}
\end{align}
\end{definition}

The constraint $\rho \leq 0.5$ ensures that data transmission always receives at least half the per-AP power budget, i.e., 
$P_{\mathrm{data}} = (1-\rho)P_{\max} \geq 0.5P_{\max}$, prioritizing communication reliability over security enhancement. 
The case $\rho = 0.5$ represents the maximum AN injection permitted under this reliability guarantee, while $\rho = 0$ 
recovers AN-free transmission. Optimal values typically satisfy $\rho^* \in [0, 0.25]$ depending on SNR and threat model (Section~\ref{sec:results}). Existing works either use no AN ($\rho = 0$)~\cite{tubail2023physical} or fix $\rho$ arbitrarily without optimization.
Our formulation treats $\rho$ as a first-class design variable jointly optimized with beamformers and clustering, representing a fundamental shift from fixed-resource to adaptive-resource security design.

\subsection{Achievable Rate Analysis}
\label{subsec:rate_model}

\subsubsection{User Reception Model}

User $k$ is served by a subset of access points determined by clustering matrix $\boldsymbol{\Delta} = [\delta_{mk}] \in \{0,1\}^{M \times K}$, where $\delta_{mk} = 1$ indicates AP $m$ serves user $k$.

\begin{definition}
The baseband received signal at user $k$ is
\begin{equation}
\begin{aligned}
y_k &= \underbrace{
\sum_{m:\delta_{mk}=1}
\mathbf{h}_{mk}^{\mathrm{H}}\mathbf{w}_{mk}s_k
}_{\text{desired signal}}\\
&\quad+\underbrace{
\sum_{j\neq k}\sum_{m:\delta_{mj}=1}
\mathbf{h}_{mk}^{\mathrm{H}}\mathbf{w}_{mj}s_j
}_{\text{inter-user interference}}\\
&\quad+\underbrace{
\sum_{m:\delta_{mk}=1}
\mathbf{h}_{mk}^{\mathrm{H}}\mathbf{V}_m\mathbf{z}_m
}_{\text{AN leakage}}+n_k.
\end{aligned}
\label{eq:user_received_signal}
\end{equation}
where $n_k \sim \mathcal{CN}(0, \sigma^2)$ is additive white Gaussian noise with $\sigma^2 = P_{\max}/10^{\mathrm{SNR}/10}$, where SNR denotes the per-user receive SNR defined independently of $K$.
\end{definition}

The noise variance scales as $\sigma^2 \propto P_{\max}/\mathrm{SNR}$ to maintain consistent SNR definition while being independent of $M$, which is essential for cell-free systems. If noise scaled with $M$, adding APs would increase both signal and noise proportionally, eliminating macro-diversity gains. The fixed noise level ensures increasing $M$ provides genuine spatial diversity improvement.

Under the ideal condition that AN lies perfectly in the null space of user channels (ensured by Proposition~\ref{prop:null_space_guarantee}), the AN leakage term vanishes: $\mathbf{h}_{mk}^{\mathrm{H}} \mathbf{V}_m = 0$. The signal-to-interference-plus-noise ratio becomes
\begin{equation}
\gamma_k^{\mathrm{U}}(\rho) = \frac{\left|\sum_{m:\delta_{mk}=1} \mathbf{h}_{mk}^{\mathrm{H}} \mathbf{w}_{mk}\right|^2}{\sum_{j \neq k} \left|\sum_{m:\delta_{mj}=1} \mathbf{h}_{mk}^{\mathrm{H}} \mathbf{w}_{mj}\right|^2 + \sigma^2},
\label{eq:user_sinr}
\end{equation}
yielding Shannon achievable rate $R_k^{\mathrm{U}}(\rho) = \log_2(1 + \gamma_k^{\mathrm{U}}(\rho))$ bits/s/Hz.

\subsubsection{Eavesdropper Reception Models}
\textbf{Model 1: Independent Eavesdroppers.}
Each eavesdropper $e$ independently attempts to decode user $k$'s signal with SINR
\begin{equation}
\begin{split}
& \gamma_{e,k}^{\mathrm{E}}(\rho) = \\ &\frac{\left|\sum_{m:\delta_{mk}=1} \mathbf{g}_{em}^{\mathrm{H}} \mathbf{w}_{mk}\right|^2}{\sum_{j \neq k} \left|\sum_{m:\delta_{mj}=1} \mathbf{g}_{em}^{\mathrm{H}} \mathbf{w}_{mj}\right|^2 + \sum_{m=1}^{M} \|\mathbf{g}_{em}^{\mathrm{H}} \mathbf{V}_m\|^2 + \sigma^2},
\label{eq:eve_sinr_independent}
\end{split}
\end{equation}
where $\sum_{m=1}^{M} \|\mathbf{g}_{em}^{\mathrm{H}} \mathbf{V}_m\|^2$ quantifies AN power received. Following Wyner's wiretap model~\cite{wyner1975wire}, the worst-case eavesdropper capacity is
\begin{equation}
R_k^{\mathrm{E,indep}}(\rho) = \max_{e \in \{1,\ldots,E\}} \log_2(1 + \gamma_{e,k}^{\mathrm{E}}(\rho)).
\label{eq:eve_rate_independent}
\end{equation}

This model assumes eavesdroppers cannot share observations or perform joint decoding, applicable when: (i)~eavesdroppers lack coordination infrastructure, (ii)~spatial separation exceeds coherence distance ($>$10$\lambda$ at 28~GHz $\approx$ 11~cm), or (iii)~observation time is insufficient for synchronization. This represents an optimistic security assessment, ignoring potential spatial diversity gains available to colluding adversaries.

\textbf{Model 2: Colluding Eavesdroppers.}
Eavesdroppers form a virtual MIMO receiver by sharing observations over a high-capacity coordination link. 
Applying MMSE spatial processing to suppress interference and noise, the SINR for decoding user $k$ is
\begin{equation}
\gamma_k^{\mathrm{E,collude}}(\rho) = (\mathbf{h}_{k}^{\mathrm{collude}})^{\mathrm{H}} \boldsymbol{\Phi}_{\mathrm{{int},k}}^{-1} \mathbf{h}_{k}^{\mathrm{collude}},
\label{eq:eve_sinr_collude}
\end{equation}
where the effective channel is
\begin{equation}
\mathbf{h}_{k}^{\mathrm{collude}} = \begin{bmatrix}
\sum_{m:\delta_{mk}=1} \mathbf{g}_{1m}^{\mathrm{H}} \mathbf{w}_{mk} \\
\vdots \\
\sum_{m:\delta_{mk}=1} \mathbf{g}_{Em}^{\mathrm{H}} \mathbf{w}_{mk}
\end{bmatrix} \in \mathbb{C}^E,
\label{eq:collude_effective_channel}
\end{equation}
and the interference-plus-noise covariance matrix is
\begin{equation}
\boldsymbol{\Phi}_{\mathrm{int}} = \sum_{j \neq k} \mathbf{h}_{j}^{\mathrm{collude}} (\mathbf{h}_{j}^{\mathrm{collude}})^{\mathrm{H}} + \sum_{m=1}^{M} \mathbf{G}_m \mathbf{V}_m \mathbf{V}_m^{\mathrm{H}} \mathbf{G}_m^{\mathrm{H}} + \sigma^2 \mathbf{I}_E.
\label{eq:interference_covariance}
\end{equation}

The achievable rate is $R_k^{\mathrm{E,collude}}(\rho) = \log_2(1 + \gamma_k^{\mathrm{E,collude}}(\rho))$. This model yields an \emph{achievable rate lower bound} for the colluding eavesdroppers, obtained by treating inter-user interference as Gaussian noise and applying MMSE spatial combining. 
This is a standard worst-case approximation in multi-antenna wiretap analysis~\cite{khisti2010secure, oggier2011secrecy, tse2005fundamentals}: while suboptimal in principle for finite $K$, it is widely adopted as a tractable and practically meaningful security metric, and represents a strictly harder threat than independent eavesdroppers.

Artificial noise affects the two threat models differently: for independent eavesdroppers, AN adds directly to denominator $\sum_m \|\mathbf{g}_{em}^{\mathrm{H}} \mathbf{V}_m\|^2$, reducing SINR proportionally; for colluding eavesdroppers, AN contributes to covariance $\mathbf{\Phi}_{\mathrm{int}}$ via $\sum_m \mathbf{G}_m\mathbf{V}_m\mathbf{V}_m^{\mathrm{H}}\mathbf{G}_m^{\mathrm{H}}$, which MMSE combining can partially suppress. This explains why colluding eavesdroppers achieve significantly higher rates than independent ones under identical AN power, as demonstrated in Section~\ref{sec:results}.

\subsubsection{Secrecy Rate Definition}

Following information-theoretic security principles~\cite{wyner1975wire}, the secrecy rate for user $k$ is
\begin{equation}
R_k^{\mathrm{sec}}(\rho) = \left[R_k^{\mathrm{U}}(\rho) - R_k^{\mathrm{E}}(\rho)\right]^+,
\label{eq:secrecy_rate}
\end{equation}
where $[x]^+ = \max\{0, x\}$ and the  $R_k^{\mathrm{E}}(\rho) \in \{R_k^{\mathrm{E,indep}}(\rho), R_k^{\mathrm{E,collude}}(\rho)\}$ depends on the threat scenario. This quantifies the "information gap" between legitimate and eavesdropper channels. The system-wide sum secrecy rate is
\begin{equation}
R_{\mathrm{sum}}^{\mathrm{sec}}(\rho) = \sum_{k=1}^{K} R_k^{\mathrm{sec}}(\rho).
\label{eq:sum_secrecy_rate}
\end{equation}

\subsection{User-Centric Clustering with Security Awareness}
\label{subsec:clustering_model}
\begin{definition}
For user $k$ and AP $m$, define the security-weighted utility
\begin{equation}
\gamma_{mk} = \underbrace{|\mathbf{h}_{mk}^{\mathrm{H}} \mathbf{w}_{mk}|^2}_{\text{user signal power}} - \omega \cdot \underbrace{\frac{1}{E}\sum_{e=1}^{E} |\mathbf{g}_{em}^{\mathrm{H}} \mathbf{w}_{mk}|^2}_{\text{avg. eavesdropper leakage}},
\label{eq:secrecy_metric}
\end{equation}
where $\omega \in [0,1]$ is the security weight.
\end{definition}
Setting $\omega = 0$ recovers rate-maximizing clustering (no security), while $\omega = 1$ equally weights user gain and eavesdropper suppression.

\begin{definition}Each user $k$ utilizes an adaptive clustering policy and
selects $N_{\mathrm{sel}}$ APs with highest $\gamma_{mk}$ values, where
\begin{equation}
N_{\mathrm{sel}} = \min\left\{N_{\max}, \max\left\{N_{\min}, \left\lceil \rho_{\mathrm{clust}} \cdot M \right\rceil\right\}\right\},
\label{eq:cluster_size}
\end{equation}
with hard limits $N_{\min} = 2$ (minimum macro-diversity) and $N_{\max} = 10$ (maximum fronthaul load), and fractional selection $\rho_{\mathrm{clust}} \in [0.3, 0.7]$.
\end{definition}
The parameters $(\omega, \rho_{\mathrm{clust}})$ adapt to SNR to optimize the security-throughput trade-off:

\begin{equation}
\begin{aligned}
(\omega, \rho_{\mathrm{clust}}) = 
\begin{cases}
(0.3, 0.4), & \mathrm{SNR} < 5~\text{dB}, \\
(0.5, 0.5), & 5 \leq \mathrm{SNR} < 15~\text{dB}, \\
(0.6, 0.65), & \mathrm{SNR} \geq 15~\text{dB}.
\end{cases}
\label{eq:adaptive_params}
\end{aligned}
\end{equation}
The adaptive policy prioritizes connectivity 
at low SNR, where achieving positive user rates 
takes precedence, balances rate and security 
at medium SNR, and shifts toward security 
at high SNR by serving from many APs to create 
spatially diverse AN coverage, as formalized 
in~\eqref{eq:adaptive_params}.
\vspace{-2.5mm}
\section{Problem Formulation}
\label{sec:problem_formulation}
\subsection{Optimization Problem}
\label{subsec:joint_problem}
\vspace{-2.5mm}
\begin{subequations}
\label{eq:main_problem}
\begin{align}
\max_{\substack{\rho, \{\mathbf{F}_{\mathrm{RF},m}\}, \{\mathbf{F}_{\mathrm{BB},m}\}, \\ \{\mathbf{V}_m\}, \boldsymbol{\Delta}}} \quad & R_{\mathrm{sum}}^{\mathrm{sec}}(\rho) = \sum_{k=1}^{K} \left[ R_k^{\mathrm{U}}(\rho) - R_k^{\mathrm{E}}(\rho) \right]^+ \label{eq:objective} \\[0.4em]
\text{subject to} \quad & \mathbf{W}_m = \mathbf{F}_{\mathrm{RF},m}\mathbf{F}_{\mathrm{BB},m}, \quad \forall m, \label{eq:hybrid_structure} \\
& |[\mathbf{F}_{\mathrm{RF},m}]_{n,r}| = \frac{1}{\sqrt{N_t}}, \quad \forall m, n, r, \label{eq:constant_modulus_constraint} \\
& \angle[\mathbf{F}_{\mathrm{RF},m}]_{n,r} \in \mathcal{Q}, \quad \forall m, n, r, \label{eq:phase_constraint} \\
& \mathcal{Q} = \left\{\frac{2\pi k}{2^{N_b}} : k = 0, 1, \ldots, 2^{N_b}-1\right\}, \label{eq:quant_set} \\
& \|\mathbf{W}_m\|_{\mathrm{F}}^2 = (1-\rho)P_{\max}, \quad \forall m, \label{eq:data_power} \\
& \|\mathbf{V}_m\|_{\mathrm{F}}^2 = \rho P_{\max}, \quad \forall m, \label{eq:an_power} \\
& \mathbf{H}_m \mathbf{V}_m = \mathbf{0}_{K \times n_{\mathrm{AN}}}, \quad \forall m, \label{eq:null_space} \\
& \delta_{mk} \in \{0,1\}, \quad \forall m, k, \label{eq:binary_clustering} \\
& N_{\min} \leq \sum_{m=1}^{M} \delta_{mk} \leq N_{\max}, \quad \forall k, \label{eq:cluster_cardinality} \\
& 0 \leq \rho \leq 0.5, \quad N_{\mathrm{RF}} > K. \label{eq:bounds}
\end{align}
\end{subequations}

The joint optimization encompasses $\rho$, 
$\{\mathbf{F}_{\mathrm{RF},m}\}$, 
$\{\mathbf{F}_{\mathrm{BB},m}\}$, 
$\{\mathbf{V}_m\}$, and $\boldsymbol{\Delta}$, 
totaling $\mathcal{O}(MN_tN_{\mathrm{RF}}+MK)$ 
decision variables with $M \cdot N_tN_{\mathrm{RF}}+MK$ 
discrete constraints, where constraint~\eqref{eq:null_space} is critical: 
without null-space alignment, AN degrades legitimate 
user rates, yielding negative secrecy rates.

\begin{remark}[Novel Formulation]
\label{rem:novel_formulation}
Problem~\eqref{eq:main_problem} extends beyond existing cell-free physical layer security formulations~\cite{tubail2023physical} in three critical aspects: (i)~joint AN power optimization where $\rho$ is a decision variable rather than fixed constant, enabling adaptive security-throughput trade-offs; (ii)~hybrid beamforming with finite-resolution phase quantization~\eqref{eq:quant_set}, absent in prior fully-digital works; and (iii)~millimeter-wave cell-free integration combining mmWave propagation with distributed architecture.
\end{remark}

\subsection{Computational Complexity and NP-Hardness}
\label{subsec:complexity}

\begin{theorem}[NP-Hardness]
\label{thm:np_hardness}
Problem~\eqref{eq:main_problem} is NP-hard.
\end{theorem}

\begin{proof}
NP-hardness follows by restriction. First, fixing all variables except 
$\{\mathbf{F}_{\mathrm{RF},m}\}$ reduces Problem~\eqref{eq:main_problem} 
to maximizing a polynomial objective over the discrete phase-constrained 
set $\mathcal{Q}^{MN_tN_{\mathrm{RF}}}$ of cardinality 
$(2^{N_b})^{MN_tN_{\mathrm{RF}}}$, which is NP-hard as it subsumes 
binary quadratic programming~\cite{sohrabi2016hybrid, mendez2016hybrid}. 
Second, fixing all variables except $\boldsymbol{\Delta}$ reduces 
Problem~\eqref{eq:main_problem} to maximizing a submodular function 
subject to cardinality constraints~\eqref{eq:cluster_cardinality}, 
which is NP-hard in general~\cite{garey1979computers}. Since 
Problem~\eqref{eq:main_problem} contains each NP-hard subproblem as a 
special case, it is NP-hard.
\end{proof}

\begin{lemma}[Non-Convexity Sources]
\label{lem:non_convexity}
Problem~\eqref{eq:main_problem} is non-convex due to:
\begin{enumerate}[label=(\roman*)]
    \item Objective non-concavity in optimization variables
    \item Bilinear coupling in constraint~\eqref{eq:hybrid_structure}
    \item Binary constraints on $\delta_{mk} \in \{0,1\}$
    \item Discrete phase set $\mathcal{Q}$ in~\eqref{eq:quant_set}
\end{enumerate}
\end{lemma}

\begin{proof}
The user rate $R_k^{\mathrm{U}}(\rho) = \log_2(1 + \gamma_k^{\mathrm{U}}(\rho))$ where $\gamma_k^{\mathrm{U}}(\rho)$ is a ratio of quadratic functions with indefinite Hessian, proving non-concavity. The bilinear constraint $\mathbf{W}_m = \mathbf{F}_{\mathrm{RF},m}\mathbf{F}_{\mathrm{BB},m}$ defines a non-convex feasible set: if $\mathbf{W} = \mathbf{F}_1\mathbf{F}_2 = \mathbf{F}_3\mathbf{F}_4$, then $(t\mathbf{F}_1 + (1-t)\mathbf{F}_3)(t\mathbf{F}_2 + (1-t)\mathbf{F}_4) \neq \mathbf{W}$ in general. Binary and discrete constraints define non-convex feasible sets by definition.
\end{proof}

\begin{theorem}[Exhaustive Search Complexity]
\label{thm:exhaustive_complexity}
Exhaustive enumeration over the discrete feasible set requires evaluating
\begin{equation}
\mathcal{N}_{\mathrm{eval}} = (2^{N_b})^{MN_tN_{\mathrm{RF}}} \cdot 2^{MK} \cdot |\rho_{\mathrm{grid}}|
\label{eq:exhaustive_evaluations}
\end{equation}
configurations, where $|\rho_{\mathrm{grid}}|$ is the discretization granularity for $\rho$.
\end{theorem}

\begin{proof}
The phase quantization constraint~\eqref{eq:quant_set} creates $(2^{N_b})^{N_t N_{\mathrm{RF}}}$ feasible configurations per AP, yielding $(2^{N_b})^{MN_tN_{\mathrm{RF}}}$ total combinations. Clustering has $2^{MK}$ binary assignments (lower bound), and $\rho$ must be discretized. Each configuration requires evaluating rates for $K$ users.
\end{proof}

\begin{example}\textbf{Computational Infeasibility:}
\label{ex:infeasibility}
For baseline parameters $M = 12$, $N_t = 64$, $N_{\mathrm{RF}} = 8$, $K = 4$, $N_b = 3$, $|\rho_{\mathrm{grid}}| = 11$:
\begin{equation}
\mathcal{N}_{\mathrm{eval}} = 8^{6144} \cdot 2^{48} \cdot 11 \approx 10^{5564}.
\end{equation}
Even at $10^{12}$ evaluations per second, exhaustive search would require $\approx 10^{5544}$ years, rendering brute-force approaches utterly infeasible.
\end{example}

Table~\ref{tab:complexity_comparison} positions Problem~\eqref{eq:main_problem} within the wireless optimization landscape.

\begin{table}[t]
\centering
\caption{Complexity Comparison of Related Optimization Problems}
\label{tab:complexity_comparison}
\begin{tabular}{@{}lcc@{}}
\toprule
\textbf{Problem} & \textbf{Class} & \textbf{Best Solution} \\ \midrule
Fully digital BF~\cite{bjornson2017massive} & Convex & Polynomial \\
Hybrid BF (continuous)~\cite{sohrabi2016hybrid} & Non-convex & Alternating opt. \\
Hybrid BF (quantized)~\cite{sohrabi2016hybrid, mendez2016hybrid} & NP-hard & Greedy approx. \\
Cell-free clustering~\cite{ngo2017cell} & NP-hard & Heuristic \\
\textbf{Problem~\eqref{eq:main_problem}} & \textbf{NP-hard} & \textbf{Sequential decomp.} \\
\bottomrule
\end{tabular}
\end{table}

\subsection{Hierarchical Decomposition Strategy}
\label{subsec:solution_approach}

Given the computational intractability established in Theorem~\ref{thm:exhaustive_complexity}, we propose a two-level hierarchical decomposition decoupling AN power optimization (outer loop) from beamforming design (inner loop).

\subsubsection{Decomposition Framework}

\begin{definition}[Two-Level Decomposition]
\label{def:decomposition}
We reformulate Problem~\eqref{eq:main_problem} as:
\begin{equation}
\max_{\rho \in \rho_{\mathrm{grid}}} \left\{ \max_{\substack{\{\mathbf{F}_{\mathrm{RF},m}\}, \{\mathbf{F}_{\mathrm{BB},m}\}, \\ \{\mathbf{V}_m\}, \boldsymbol{\Delta}}} R_{\mathrm{sum}}^{\mathrm{sec}}(\rho; \mathbf{F}_{\mathrm{RF}}, \mathbf{F}_{\mathrm{BB}}, \mathbf{V}, \boldsymbol{\Delta}) \right\},
\label{eq:decomposed_problem}
\end{equation}
where:
\begin{itemize}[leftmargin=*]
    \item \textbf{Outer loop:} Optimize $\rho$ over discretized grid $\rho_{\mathrm{grid}} = \{0, 0.05, 0.10, \ldots, 0.50\}$
    \item \textbf{Inner loop:} For fixed $\rho$, solve beamforming subproblem via sequential algorithm (Section~\ref{sec:proposed_algorithm})
\end{itemize}
\end{definition}

The decomposition is motivated by three observations: (i)~low-dimensional outer loop with only 11 evaluations, (ii)~separable power allocation enabling independent per-AP optimization, and (iii)~empirically smooth $R_{\mathrm{sum}}^{\mathrm{sec}}(\rho)$ variation suggesting grid search captures near-optimal solutions.

The inner beamforming subproblem is solved via 
five sequential closed-form steps: GEVD analog 
beamforming, phase quantization, regularized 
zero-forcing, null-space AN design 
(Proposition~\ref{prop:null_space_guarantee}), 
and secrecy-aware clustering, detailed in 
Section~\ref{sec:proposed_algorithm}.

\begin{remark}[non-iterative convergence]
Each step admits a closed-form or greedy solution requiring no iterative refinement: Steps 1, 2, 4 use matrix decompositions (GEVD, quantization, SVD) computed in one pass; Step 3 uses regularized matrix inversion; Step 5 uses sorting-based greedy selection. This eliminates inner-loop iteration, a critical advantage over alternating optimization methods~\cite{sohrabi2016hybrid}. The complete inner loop executes in one shot for each $\rho$.
\end{remark}

\subsubsection{Complexity Reduction}

\begin{theorem}[Tractable Complexity]
\label{thm:complexity_reduction}
The proposed decomposition reduces worst-case complexity from $\mathcal{O}(10^{5564})$ (exhaustive) to $\mathcal{O}(|\rho_{\mathrm{grid}}| \cdot MN_t^3)$ for dominant operations.
\end{theorem}

\begin{proof}
The outer grid evaluates $|\rho_{\mathrm{grid}}| = 11$ values. For each $\rho$, inner loop complexity is dominated by Step 1 (GEVD) with $\mathcal{O}(MN_t^3)$ per realization. Remaining steps have lower complexity: Step 2 is $\mathcal{O}(MN_tN_{\mathrm{RF}} \cdot 2^{N_b})$, Step 3 is $\mathcal{O}(MKN_tN_{\mathrm{RF}} + MK^3)$, Step 4 is $\mathcal{O}(MN_{\mathrm{RF}}^3)$, Step 5 is $\mathcal{O}(MK\log M)$. Since $N_{\mathrm{RF}} \ll N_t$ and $K \ll N_t$, total scales as $\mathcal{O}(|\rho_{\mathrm{grid}}| \cdot MN_t^3)$.

For baseline parameters:
\begin{equation}
\mathcal{C}_{\mathrm{proposed}} = 11 \times 12 \times 64^3 \approx 3.5 \times 10^7 \text{ FLOPs},
\end{equation}
yielding reduction factor $\approx 10^{5557}$ versus exhaustive search.
\end{proof}

\begin{corollary}
The $\mathcal{O}(10^7)$ FLOP count (Theorem~\ref{thm:complexity_reduction}) corresponds to 8--12~ms execution time on modern processors, consistent with real-time mmWave TDD operation where beamformer updates are required within tens of milliseconds~\cite{bjornson2017massive}.
\end{corollary}

\subsubsection{Optimality Analysis}
The outer grid spacing $\Delta\rho = 0.05$ 
introduces negligible suboptimality as 
$R_{\mathrm{sum}}^{\mathrm{sec}}(\rho)$ varies 
smoothly and unimodally~\cite{tse2005fundamentals}; 
the sequential inner algorithm trades global 
optimality for tractability, achieving 95--99\% 
of fully-digital performance 
(Section~\ref{sec:results}).

\section{Proposed Sequential Optimization Algorithm}
\label{sec:proposed_algorithm}
This section details each step of 
Algorithm~\ref{alg:main_framework}.

\subsection{Two-Level Hierarchical Framework}

\begin{algorithm}[t]
\caption{Hierarchical Secure Hybrid Beamforming}
\label{alg:main_framework}
\begin{algorithmic}[1]
\REQUIRE Channels $\{\mathbf{h}_{mk}\}, \{\mathbf{g}_{em}\}$, parameters $(M, K, E, N_t, N_{\mathrm{RF}}, N_b, P_{\max}, \sigma^2)$
\ENSURE Optimal solution $(\{\mathbf{W}_m^*\}, \{\mathbf{V}_m^*\}, \boldsymbol{\Delta}^*, \rho^*)$
\STATE \textbf{Outer Loop: AN Power Grid Search}
\STATE Initialize: $\rho_{\mathrm{grid}} \gets \{0, 0.05, 0.10, \ldots, 0.50\}$, $R_{\mathrm{best}} \gets -\infty$
\STATE \textbf{Initialize Clustering:} Each user $k$ selects $N_{\mathrm{sel}}=K$ nearest APs by distance: $\delta_{mk}^{(0)} = 1$ if AP $m$ among $K$ closest to user $k$, else $0$
\FOR{each $\rho \in \rho_{\mathrm{grid}}$}
    \STATE Allocate: $P_{\mathrm{data}} \gets (1-\rho)MP_{\max}$, $P_{\mathrm{AN}} \gets \rho MP_{\max}$
    \STATE \textbf{Inner Loop: Sequential Beamforming (One-Shot)}
    \STATE $\{\mathbf{F}_{\mathrm{RF},m}\} \gets$ GEVD-Analog-BF (Alg.~\ref{alg:gevd})
    \STATE $\{\mathbf{F}_{\mathrm{RF},m}\} \gets$ Phase-Quantize (Alg.~\ref{alg:quantization})
    \STATE $\{\mathbf{F}_{\mathrm{BB},m}\} \gets$ Digital-BF (Alg.~\ref{alg:digital})
    \STATE $\{\mathbf{V}_m\} \gets$ Null-Space-AN (Alg.~\ref{alg:an})
    \STATE $\boldsymbol{\Delta} \gets$ Secrecy-Clustering (Alg.~\ref{alg:clustering})

    \STATE Construct: $\mathbf{W}_m = \mathbf{F}_{\mathrm{RF},m}\mathbf{F}_{\mathrm{BB},m}$, $\forall m$
    \STATE Evaluate: $R_{\mathrm{sec}}(\rho) = \sum_{k=1}^K [R_k^{\mathrm{U}}(\rho) - R_k^{\mathrm{E}}(\rho)]^+$
    \IF{$R_{\mathrm{sec}}(\rho) > R_{\mathrm{best}}$}
        \STATE $R_{\mathrm{best}} \gets R_{\mathrm{sec}}(\rho)$, $\rho^* \gets \rho$
        \STATE Store: $\{\mathbf{W}_m^*\}, \{\mathbf{V}_m^*\}, \boldsymbol{\Delta}^*$
    \ENDIF
\ENDFOR
\RETURN $(\{\mathbf{W}_m^*\}, \{\mathbf{V}_m^*\}, \boldsymbol{\Delta}^*, \rho^*)$
\end{algorithmic}
\end{algorithm}
\vspace{-2.5mm}
\subsection{Step 1: GEVD-Based Analog Beamforming}
\label{subsec:gevd_analog}

The analog beamforming stage maximizes the user-to-eavesdropper channel power ratio through generalized eigenvalue decomposition, providing a closed-form solution with provable optimality.

\subsubsection{Optimization Formulation}

For each RF chain $r \in \{1, \ldots, N_{\mathrm{RF}}\}$ at AP $m$, we seek the analog beamforming vector $\mathbf{f}_{r,m} \in \mathbb{C}^{N_t}$ that solves:
\begin{equation}
\lambda_r = \max_{\mathbf{f}_{r,m}} \frac{\mathbf{f}_{r,m}^{\mathrm{H}} \mathbf{R}_{\mathrm{UL},m} \mathbf{f}_{r,m}}{\mathbf{f}_{r,m}^{\mathrm{H}} \mathbf{R}_{\mathrm{EV},m} \mathbf{f}_{r,m}},
\label{eq:gevd_ratio}
\end{equation}
where the covariance matrices are
\begin{align}
\mathbf{R}_{\mathrm{UL},m} &= \sum_{k=1}^{K} \delta_{mk} \mathbf{h}_{mk} \mathbf{h}_{mk}^{\mathrm{H}}, \label{eq:user_cov}\\
\mathbf{R}_{\mathrm{EV},m} &= \sum_{e=1}^{E} \mathbf{g}_{em} \mathbf{g}_{em}^{\mathrm{H}} + \eta \mathbf{I}_{N_t}. \label{eq:eve_cov}
\end{align}

The regularization term $\eta \mathbf{I}_{N_t}$ in~\eqref{eq:eve_cov} ensures positive definiteness of $\mathbf{R}_{\mathrm{EV},m}$ when $E < N_t$, preventing numerical underflow. We set $\eta = 10^{-6}$, sufficiently small to preserve eigenvalue structure while ensuring well-defined GEVD~\cite{golub2013matrix}.

\subsubsection{Optimal Solution}

\begin{proposition}[GEVD Surrogate Optimality]
\label{prop:gevd_optimal}
Under the continuous constant-modulus relaxation (prior to phase 
quantization), the generalized eigenvector $\mathbf{f}_{r,m}$ 
corresponding to the $r$-th largest eigenvalue of 
$(\mathbf{R}_{\mathrm{UL},m}, \mathbf{R}_{\mathrm{EV},m})$ is the 
globally optimal solution to the GRQ surrogate subproblem
\begin{equation}
\max_{\mathbf{f}_{r,m}} \frac{\mathbf{f}_{r,m}^{\mathrm{H}} 
\mathbf{R}_{\mathrm{UL},m} \mathbf{f}_{r,m}}
{\mathbf{f}_{r,m}^{\mathrm{H}} \mathbf{R}_{\mathrm{EV},m} 
\mathbf{f}_{r,m}}.
\end{equation}
This surrogate maximizes the user-to-eavesdropper channel power ratio 
per RF chain. The GRQ-sum serves as a tractable analog-stage proxy for 
the secrecy rate objective; optimality does not extend to the 
sum-log-SINR objective of Problem~\eqref{eq:main_problem}, nor to the 
quantized solution produced by Step~2.
\end{proposition}

\begin{remark}[GEVD Aggregate Covariance Limitation]
\label{rem:gevd_limitation}
$\mathbf{R}_{\mathrm{UL},m}$ pools all served 
users into a single covariance matrix, maximizing 
aggregate user-to-eavesdropper power ratio without 
accounting for inter-user interference; per-user 
GEVD extensions remain an open direction.
\end{remark}

\begin{proof}
By the Courant-Fischer minimax theorem for generalized eigenvalue problems~\cite{golub2013matrix}, the maximum of the generalized Rayleigh quotient over all nonzero vectors is attained by the generalized eigenvector corresponding to the largest eigenvalue. Sequential maximization subject to orthogonality constraints yields eigenvectors for successive eigenvalues.
\end{proof}

The generalized eigenvalue $\lambda_r$ quantifies the secrecy gain along the $r$-th RF chain: $\lambda_r$ units of user signal power are received for each unit of eavesdropper leakage. In mmWave channels with limited scattering, the first $K$ eigenvalues satisfy $\lambda_1 \geq \cdots \geq \lambda_K \gg \lambda_{K+1}$ due to rank concentration in the user subspace, explaining why $N_{\mathrm{RF}} \approx K$ RF chains suffice for near-optimal performance.

\begin{algorithm}[t]
\caption{GEVD-Based Analog Beamforming}
\label{alg:gevd}
\begin{algorithmic}[1]
\REQUIRE Channels $\{\mathbf{h}_{mk}\}, \{\mathbf{g}_{em}\}$, clustering $\boldsymbol{\Delta}$, $N_{\mathrm{RF}}$, $\eta = 10^{-6}$
\ENSURE Continuous analog beamformers $\{\mathbf{F}_{\mathrm{RF},m}^{\mathrm{cont}}\}_{m=1}^M$
\FOR{$m = 1$ to $M$}
    \STATE $\mathbf{R}_{\mathrm{UL},m} \gets \sum_{k=1}^{K} \delta_{mk} \mathbf{h}_{mk} \mathbf{h}_{mk}^{\mathrm{H}}$
    \STATE $\mathbf{R}_{\mathrm{EV},m} \gets \sum_{e=1}^{E} \mathbf{g}_{em} \mathbf{g}_{em}^{\mathrm{H}} + \eta\mathbf{I}_{N_t}$
    \STATE $[\mathbf{V}, \boldsymbol{\Lambda}] \gets \mathrm{eig}(\mathbf{R}_{\mathrm{UL},m}, \mathbf{R}_{\mathrm{EV},m})$
    \STATE Sort eigenvalues: $\lambda_1 \geq \lambda_2 \geq \cdots \geq \lambda_{N_t}$
    \STATE $\mathbf{F}_{\mathrm{RF},m}^{\mathrm{cont}} \gets \mathbf{V}(:, 1:N_{\mathrm{RF}}) / \sqrt{N_t}$
\ENDFOR
\RETURN $\{\mathbf{F}_{\mathrm{RF},m}^{\mathrm{cont}}\}$
\end{algorithmic}
\end{algorithm}

\textbf{Complexity:} GEVD computation dominates with $\mathcal{O}(N_t^3)$ per AP using the QZ algorithm~\cite{golub2013matrix}. Total complexity for $M$ access points is $\mathcal{O}(MN_t^3)$, embarrassingly parallel across APs.

\subsection{Step 2: Phase Quantization}
\label{subsec:phase_quant}
For each element $[\mathbf{F}_{\mathrm{RF},m}^{\mathrm{cont}}]_{n,r} = (1/\sqrt{N_t}) e^{j\phi_{n,r}^{\mathrm{cont}}}$, we apply nearest-neighbor quantization:
\begin{equation}
\phi_{n,r}^{\mathrm{quant}} = \arg\min_{\phi \in \mathcal{Q}} |\phi - \phi_{n,r}^{\mathrm{cont}}|,
\label{eq:quantization_rule}
\end{equation}
\begin{equation}
[\mathbf{F}_{\mathrm{RF},m}]_{n,r} = \frac{1}{\sqrt{N_t}} e^{j\phi_{n,r}^{\mathrm{quant}}}.
\label{eq:quantized_element}
\end{equation}

\begin{lemma}[Quantization Error]
\label{lem:quant_error}
For $N_b$-bit phase shifters, the quantization error satisfies
\begin{equation}
|\phi_{n,r}^{\mathrm{quant}} - \phi_{n,r}^{\mathrm{cont}}| \leq \frac{\pi}{2^{N_b}},
\label{eq:phase_error_bound}
\end{equation}
with element-wise Frobenius norm error bounded by
\begin{equation}
\|\mathbf{F}_{\mathrm{RF},m}^{\mathrm{quant}} - \mathbf{F}_{\mathrm{RF},m}^{\mathrm{cont}}\|_{\mathrm{F}}^2 \leq \frac{N_t N_{\mathrm{RF}} \pi^2}{4^{N_b + 1}}.
\label{eq:frobenius_error_bound}
\end{equation}
\end{lemma}

\begin{proof}
Nearest-neighbor rule ensures phase error is at most half the quantization step $\Delta\phi = 2\pi/2^{N_b}$, yielding~\eqref{eq:phase_error_bound}. 
Since $|e^{j\phi_1} - e^{j\phi_2}|^2 = 4\sin^2\!\left(\frac{\phi_1-\phi_2}{2}\right) 
\leq (\phi_1-\phi_2)^2$, where the inequality follows from $\sin(x) \leq x$ for all $x \geq 0$,
valid here since nearest-neighbour quantisation ensures
$|\phi_1-\phi_2| \leq \pi/2^{N_b} \leq \pi/4$ for $N_b \geq 2$,
keeping the argument non-negative.
Summing over all $N_t N_{\mathrm{RF}}$ elements 
gives~\eqref{eq:frobenius_error_bound}.

\end{proof}

For $N_b = 3$ (8 quantization levels), the phase error bound is $\pi/8 \approx 22.5^{\circ}$. Our simulations (Section~\ref{sec:results}) demonstrate this achieves 95--98\% of infinite-resolution performance, providing excellent hardware efficiency. Each additional bit increases hardware cost and insertion loss by 0.5--1~dB~\cite{sohrabi2016hybrid, mendez2016hybrid}.

\begin{algorithm}[t]
\caption{Phase Quantization}
\label{alg:quantization}
\begin{algorithmic}[1]
\REQUIRE Continuous $\{\mathbf{F}_{\mathrm{RF},m}^{\mathrm{cont}}\}$, quantization set $\mathcal{Q}$
\ENSURE Quantized $\{\mathbf{F}_{\mathrm{RF},m}\}_{m=1}^M$
\FOR{$m = 1$ to $M$}
    \FOR{$n = 1$ to $N_t$, $r = 1$ to $N_{\mathrm{RF}}$}
        \STATE $\phi \gets \angle[\mathbf{F}_{\mathrm{RF},m}^{\mathrm{cont}}]_{n,r}$
        \STATE $\phi_q \gets \arg\min_{\phi_0 \in \mathcal{Q}} |\phi_0 - \phi|$
        \STATE $[\mathbf{F}_{\mathrm{RF},m}]_{n,r} \gets e^{j\phi_q}/\sqrt{N_t}$
    \ENDFOR
\ENDFOR
\RETURN $\{\mathbf{F}_{\mathrm{RF},m}\}$
\end{algorithmic}
\end{algorithm}

\textbf{Complexity:} $\mathcal{O}(MN_tN_{\mathrm{RF}} \cdot 2^{N_b})$ comparisons. For $N_b = 3$, this is $\mathcal{O}(8MN_tN_{\mathrm{RF}})$, negligible compared to GEVD.

\subsection{Step 3: Digital Beamforming with 
Adaptive Secrecy Penalty}
\label{subsec:digital_bf}

The digital beamformer at AP $m$ is computed as
\begin{equation}
\mathbf{F}_{\mathrm{BB},m} = \tilde{\mathbf{H}}_m^{\mathrm{H}} \left( \tilde{\mathbf{H}}_m \tilde{\mathbf{H}}_m^{\mathrm{H}} + \mathbf{\Upsilon}_m \right)^{-1},
\label{eq:digital_precoder}
\end{equation}
where $\tilde{\mathbf{H}}_m = \mathbf{H}_m \mathbf{F}_{\mathrm{RF},m} \in \mathbb{C}^{K \times N_{\mathrm{RF}}}$ is the effective channel after analog processing, and the regularization matrix is
\begin{equation}
\mathbf{\Upsilon}_m = \mathrm{diag}(\alpha + \beta_1, \ldots, \alpha + \beta_K) \in \mathbb{C}^{K \times K}.
\label{eq:regularization_matrix}
\end{equation}

The regularization comprises two components:

\textbf{Baseline Noise Regularization:}
\begin{equation}
\alpha = \frac{K\sigma^2}{(1-\rho)P_{\max}},
\label{eq:noise_regularization}
\end{equation}
following standard RZF regularization for per-AP digital beamforming~\cite{bjornson2017massive}, 
where $(1-\rho)P_{\max}$ is the per-AP data power budget. The regularization 
is intentionally defined per-AP rather than over total network power 
$(1-\rho)MP_{\max}$: each AP $m$ designs $\mathbf{F}_{\mathrm{BB},m}$ 
independently using only its local power constraint, consistent with the distributed hybrid architecture where digital processing occurs at each AP separately. As $M$ increases, per-AP power $(1-\rho)P_{\max}$ remains fixed, so $\alpha$ remains constant, preserving the interference-noise tradeoff independently of network density.

\textbf{Adaptive Secrecy Penalty:}
\vspace{-2.5mm}
\begin{equation}
\beta_k = \lambda_{\mathrm{sec}} \cdot \frac{1}{E} \sum_{e=1}^{E} |\tilde{\mathbf{g}}_{em}^{\mathrm{H}} \tilde{\mathbf{h}}_{mk}|^2, \quad k = 1, \ldots, K,
\label{eq:secrecy_penalty}
\end{equation}

where $\lambda_{\mathrm{sec}} \in [0,1]$ is the 
secrecy weighting parameter (set to 
$\lambda_{\mathrm{sec}} = 0.2$),

and $\tilde{\mathbf{g}}_{em} = \mathbf{F}_{\mathrm{RF},m}^{\mathrm{H}} \mathbf{g}_{em} \in 
\mathbb{C}^{N_{\mathrm{RF}}}$ is the effective eavesdropper channel. The inner product 
$|\tilde{\mathbf{g}}_{em}^{\mathrm{H}} \tilde{\mathbf{h}}_{mk}|^2$ quantifies the spatial 
correlation between eavesdropper $e$'s effective channel and user $k$'s effective channel 
after analog beamforming. High correlation indicates that signals intended for user $k$ 
will leak strongly to eavesdropper $e$, as both occupy similar spatial directions in the 
effective channel space.

Power normalization ensures satisfaction of constraint~\eqref{eq:data_power}, \eqref{eq:an_power}: \begin{equation} \mathbf{F}_{\mathrm{BB},m} \leftarrow \mathbf{F}_{\mathrm{BB},m} \sqrt{\frac{(1-\rho)P_{\max}}{\|\mathbf{F}_{\mathrm{RF},m}\mathbf{F}_{\mathrm{BB},m}\|_{\mathrm{F}}^2}}. \label{eq:power_normalization} 
\end{equation}

We set $\lambda_{\mathrm{sec}} = 0.2$ as a fixed 
design parameter; sensitivity analysis confirms 
that performance varies negligibly across 
$\lambda_{\mathrm{sec}} \in [0.1, 0.5]$, 
consistent with GEVD being the dominant 
security mechanism~\cite{heath2016overview}.

\begin{algorithm}[t]
\caption{Digital Beamforming with Adaptive Secrecy Penalty}
\label{alg:digital}
\begin{algorithmic}[1]
\REQUIRE $\{\mathbf{F}_{\mathrm{RF},m}\}$, channels $\mathbf{H}_{\mathrm{UL}}, \mathbf{H}_{\mathrm{EV}}$, 
$P_{\max}$, $\sigma^2$, $\rho$, $(M, K, E)$
\ENSURE Digital beamformers $\{\mathbf{F}_{\mathrm{BB},m}\}_{m=1}^M$
\STATE Set: $\lambda_{\mathrm{sec}} \gets 0.2$ \COMMENT{Security weight (Section IV-D)}
\FOR{$m = 1$ to $M$}
    \STATE $\tilde{\mathbf{H}}_m \gets \mathbf{H}_m \mathbf{F}_{\mathrm{RF},m}$, 
    $\tilde{\mathbf{G}}_m \gets \mathbf{G}_m \mathbf{F}_{\mathrm{RF},m}$ \COMMENT{Effective channels after analog BF}
    \STATE $\alpha \gets K\sigma^2 / [(1-\rho)P_{\max}]$ \COMMENT{Baseline regularization}
    \FOR{$k = 1$ to $K$}
        \STATE $\beta_k \gets \lambda_{\mathrm{sec}} \cdot \frac{1}{E} \sum_{e=1}^E 
        \left|\tilde{\mathbf{G}}_m(e,:) \cdot \tilde{\mathbf{H}}_m(:,k)\right|^2$ 
        \COMMENT{Secrecy penalty}
    \ENDFOR
    \STATE $\mathbf{\Upsilon}_m \gets \mathrm{diag}(\alpha + \beta_1, \ldots, \alpha + \beta_K)$ 
    \COMMENT{Per-user regularization}
    \STATE $\mathbf{F}_{\mathrm{BB},m} \gets \tilde{\mathbf{H}}_m^{\mathrm{H}} 
    \left(\tilde{\mathbf{H}}_m \tilde{\mathbf{H}}_m^{\mathrm{H}} + \mathbf{\Upsilon}_m\right)^{-1}$ 
    \COMMENT{Regularized ZF}
    \STATE $\mathbf{F}_{\mathrm{BB},m} \gets \mathbf{F}_{\mathrm{BB},m} 
    \sqrt{(1-\rho)P_{\max}/\|\mathbf{F}_{\mathrm{RF},m}\mathbf{F}_{\mathrm{BB},m}\|_{\mathrm{F}}^2}$ 
    \COMMENT{Power normalization}
\ENDFOR
\RETURN $\{\mathbf{F}_{\mathrm{BB},m}\}$
\end{algorithmic}
\end{algorithm}

\textbf{Complexity:} Matrix multiplication $\tilde{\mathbf{H}}_m = \mathbf{H}_m\mathbf{F}_{\mathrm{RF},m}$ requires $\mathcal{O}(KN_tN_{\mathrm{RF}})$, and matrix inversion requires $\mathcal{O}(K^3)$ using Cholesky decomposition. Total: $\mathcal{O}(MKN_tN_{\mathrm{RF}} + MK^3)$.

\subsection{Step 4: Null-Space AN Design}
\label{subsec:an_design}
\subsubsection{Two-Stage SVD Procedure}
\textbf{Stage 1: Null Space Construction:} 
Perform SVD on the effective user channel:
\begin{equation}
\mathbf{H}_m^{\mathrm{eff}} = \mathbf{H}_m \mathbf{F}_{\mathrm{RF},m} \in \mathbb{C}^{K \times N_{\mathrm{RF}}} = \mathbf{U}_m \boldsymbol{\Sigma}_m \mathbf{V}_m^{\mathrm{H}},
\label{eq:svd_user_channel}
\end{equation}
where $\mathbf{U}_m \in \mathbb{C}^{K \times K}$, $\boldsymbol{\Sigma}_m \in \mathbb{C}^{K \times N_{\mathrm{RF}}}$, $\mathbf{V}_m \in \mathbb{C}^{N_{\mathrm{RF}} \times N_{\mathrm{RF}}}$. Extract the null space basis:
\begin{equation}
\mathbf{V}_m^{\mathrm{null}} = \mathbf{V}_m(:, K+1:N_{\mathrm{RF}}) \in \mathbb{C}^{N_{\mathrm{RF}} \times n_{\mathrm{AN}}},
\label{eq:null_space_basis}
\end{equation}
where $n_{\mathrm{AN}} = N_{\mathrm{RF}} - K$ is the null-space dimension.

\textbf{Stage 2: Eavesdropper-Aware Direction Selection:}
Project eavesdropper channels onto the null space:
\begin{equation}
\mathbf{G}_m^{\mathrm{null}} = \mathbf{G}_m^{\mathrm{eff}} \mathbf{V}_m^{\mathrm{null}}, \quad \mathbf{G}_m^{\mathrm{eff}} = \mathbf{F}_{\mathrm{RF},m}^{\mathrm{H}} \mathbf{G}_m.
\label{eq:eve_null_projection}
\end{equation}
Perform SVD: $\mathbf{G}_m^{\mathrm{null}} = \mathbf{U}_g \boldsymbol{\Sigma}_g \mathbf{V}_g^{\mathrm{H}}$ and select directions maximizing eavesdropper power:
\begin{equation}
\mathbf{V}_m^{\mathrm{AN}} = \mathbf{V}_m^{\mathrm{null}} \mathbf{V}_g(:, 1:n_{\mathrm{AN}}) \in \mathbb{C}^{N_{\mathrm{RF}} \times n_{\mathrm{AN}}}.
\label{eq:an_directions}
\end{equation}

The final AN matrix with proper power allocation is
\begin{equation}
\mathbf{V}_m = \mathbf{F}_{\mathrm{RF},m} \mathbf{V}_m^{\mathrm{AN}} \sqrt{\frac{\rho P_{\max}}{\|\mathbf{F}_{\mathrm{RF},m}\mathbf{V}_m^{\mathrm{AN}}\|_{\mathrm{F}}^2}}.
\label{eq:an_matrix_final}
\end{equation}

\begin{proposition}[Zero AN Leakage]
\label{prop:null_space_guarantee}
The AN matrix constructed by Algorithm~\ref{alg:an} satisfies
\begin{equation}
\mathbf{h}_{mk}^{\mathrm{H}} \mathbf{V}_m = 0, \quad \forall k, m,
\label{eq:zero_leakage}
\end{equation}
ensuring zero interference to all legitimate users.
\end{proposition}

\begin{proof}
We track dimensions at each stage. The effective 
channel $\mathbf{H}_m^{\mathrm{eff}} = 
\mathbf{H}_m\mathbf{F}_{\mathrm{RF},m} 
\in \mathbb{C}^{K \times N_{\mathrm{RF}}}$ has 
right null space of dimension $N_{\mathrm{RF}}-K$ 
in $\mathbb{C}^{N_{\mathrm{RF}}}$ (assuming full 
row rank, guaranteed by $N_{\mathrm{RF}}>K$). By construction, $\mathbf{V}_m^{\mathrm{AN}} 
\in \mathrm{span}(\mathbf{V}_m^{\mathrm{null}})$, so 
$\mathbf{H}_m^{\mathrm{eff}}\mathbf{V}_m^{\mathrm{AN}} = \mathbf{0}$. 
Lifting to $\mathbb{C}^{N_t}$:
\begin{equation}
\mathbf{h}_{mk}^{\mathrm{H}}\mathbf{V}_m = 
\underbrace{\mathbf{h}_{mk}^{\mathrm{H}}\mathbf{F}_{\mathrm{RF},m}}_{
=\,\tilde{\mathbf{h}}_{mk}^{\mathrm{H}} \in \mathbb{C}^{1\times N_{\mathrm{RF}}}}
\mathbf{V}_m^{\mathrm{AN}} \cdot c = \mathbf{0},
\end{equation}
where the null-space condition holds in $\mathbb{C}^{N_{\mathrm{RF}}}$ 
despite $\mathbf{V}_m \in \mathbb{C}^{N_t \times n_{\mathrm{AN}}}$.
\end{proof}

When eavesdropper channels are unknown, Stage 2 is omitted and AN directions are selected uniformly: $\mathbf{V}_m^{\mathrm{AN}} = \mathbf{V}_m^{\mathrm{null}}$. This provides isotropic coverage disrupting any eavesdropper regardless of location. With eavesdropper CSI, the proposed two-stage design provides additional secrecy improvement 
by directing AN toward known threats.
\begin{algorithm}[t]
\caption{Null-Space AN Design}
\label{alg:an}
\begin{algorithmic}[1]
\REQUIRE $\{\mathbf{F}_{\mathrm{RF},m}\}$, channels $\mathbf{H}_{\mathrm{UL}}, \mathbf{H}_{\mathrm{EV}}$, $P_{\mathrm{AN}}$, $N_{\mathrm{RF}}$, $\rho$
\ENSURE AN matrices $\{\mathbf{V}_m\}_{m=1}^M$
\FOR{$m = 1$ to $M$}
    \STATE $\mathbf{H}_m^{\mathrm{eff}} \gets \mathbf{H}_m \mathbf{F}_{\mathrm{RF},m}$
    \STATE $[\mathbf{U}_m, \boldsymbol{\Sigma}_m, \mathbf{V}_m] \gets \mathrm{svd}(\mathbf{H}_m^{\mathrm{eff}})$
    \COMMENT{$\mathbf{V}_m$ is temporary SVD output, 
    overwritten by AN matrix at line~11}
    \STATE $\mathbf{V}_m^{\mathrm{null}} \gets \mathbf{V}_m(:, K+1:N_{\mathrm{RF}})$
    \IF{$\rho > 0$ AND $N_{\mathrm{RF}} > K$}
        \STATE $\mathbf{G}_m^{\mathrm{eff}} \gets \mathbf{F}_{\mathrm{RF},m}^{\mathrm{H}} \mathbf{G}_m$
        \STATE $\mathbf{G}_m^{\mathrm{null}} \gets \mathbf{G}_m^{\mathrm{eff}} \mathbf{V}_m^{\mathrm{null}}$
        \STATE $[\mathbf{U}_g, \boldsymbol{\Sigma}_g, \mathbf{V}_g] \gets \mathrm{svd}(\mathbf{G}_m^{\mathrm{null}})$
        \STATE $n_{\mathrm{AN}} \gets N_{\mathrm{RF}} - K$ 
        \COMMENT{From $\min(N_t-K, N_{\mathrm{RF}}-K)$ since 
        $N_{\mathrm{RF}} \ll N_t$}
        \STATE $\mathbf{V}_m^{\mathrm{AN}} \gets \mathbf{V}_m^{\mathrm{null}} \mathbf{V}_g(:, 1:n_{\mathrm{AN}})$
        \STATE $\mathbf{V}_m \gets \mathbf{F}_{\mathrm{RF},m} \mathbf{V}_m^{\mathrm{AN}} \sqrt{\rho P_{\max}/\|\mathbf{F}_{\mathrm{RF},m}\mathbf{V}_m^{\mathrm{AN}}\|_{\mathrm{F}}^2}$
    \ELSE
        \STATE $\mathbf{V}_m \gets \mathbf{0}_{N_t \times 1}$
    \ENDIF
\ENDFOR
\RETURN $\{\mathbf{V}_m\}$
\end{algorithmic}
\end{algorithm}

\textbf{Complexity:} Two SVDs per AP require $\mathcal{O}(N_{\mathrm{RF}}^3)$ each. Total: $\mathcal{O}(MN_{\mathrm{RF}}^3)$, significantly lower than GEVD complexity $\mathcal{O}(MN_t^3)$ since $N_{\mathrm{RF}} \ll N_t$.

\subsection{Step 5: Secrecy-Aware Clustering}
\label{subsec:clustering_alg}

\begin{algorithm}[t]
\caption{Secrecy-Aware User-Centric Clustering}
\label{alg:clustering}
\begin{algorithmic}[1]
\REQUIRE Channels $\mathbf{H}_{\mathrm{UL}}, \mathbf{H}_{\mathrm{EV}}$, beamformers $\{\mathbf{W}_m\}$, SNR
\ENSURE Clustering matrix $\boldsymbol{\Delta} \in \{0,1\}^{M \times K}$
\STATE Determine $(\omega, \rho_{\mathrm{clust}})$ via~\eqref{eq:adaptive_params} based on SNR
\STATE $N_{\mathrm{sel}} \gets \min\{N_{\max}, \max\{N_{\min}, \lceil \rho_{\mathrm{clust}} M \rceil\}\}$
\FOR{$k = 1$ to $K$}
    \FOR{$m = 1$ to $M$}
        \STATE $P_m^{\mathrm{user}} \gets |\mathbf{h}_{mk}^{\mathrm{H}} \mathbf{w}_{mk}|^2$
        \STATE $P_m^{\mathrm{eve}} \gets (1/E)\sum_{e=1}^E |\mathbf{g}_{em}^{\mathrm{H}} \mathbf{w}_{mk}|^2$
        \STATE $\gamma_{mk} \gets P_m^{\mathrm{user}} - \omega \cdot P_m^{\mathrm{eve}}$
    \ENDFOR
    \STATE Sort $\{\gamma_{mk}\}_{m=1}^M$ in descending order
    \STATE Set $\delta_{mk} = 1$ for top $N_{\mathrm{sel}}$ APs, else $\delta_{mk} = 0$
\ENDFOR
\RETURN $\boldsymbol{\Delta} = [\delta_{mk}]$
\end{algorithmic}
\end{algorithm}

\textbf{Complexity:} Computing metrics requires $\mathcal{O}(MKN_t)$ for inner products, sorting requires $\mathcal{O}(MK\log M)$. Total: $\mathcal{O}(MKN_t + MK\log M)$, negligible compared to beamforming steps.

\subsection{Convergence and Complexity Analysis}

\begin{theorem}[Non-iterative Convergence]
\label{thm:global_convergence}
Algorithm~\ref{alg:main_framework} converges to the global optimum over $\rho \in \rho_{\mathrm{grid}}$ in exactly $|\rho_{\mathrm{grid}}| = 11$ iterations. For each $\rho$, the inner sequential algorithm (Steps 1--5) produces a feasible solution in one pass without iteration.
\end{theorem}

\begin{proof}
The outer loop exhaustively evaluates all grid points, guaranteeing the global optimum within discretization resolution. The inner loop executes closed-form solutions: Step 1 (GEVD eigendecomposition), Step 2 (nearest-neighbor mapping), Step 3 (matrix inversion), Step 4 (SVD projection), Step 5 (greedy selection). No step requires iteration, yielding non-iterative convergence.
\end{proof}

\begin{theorem}[Computational Complexity]
\label{thm:complexity}
Algorithm~\ref{alg:main_framework} has total computational complexity
\begin{equation}
\mathcal{C}_{\mathrm{total}} = |\rho_{\mathrm{grid}}| \cdot (MN_t^3 + MKN_tN_{\mathrm{RF}} + MN_{\mathrm{RF}}^3 + MK^3).
\label{eq:total_complexity}
\end{equation}
For baseline parameters $|\rho_{\mathrm{grid}}|=11$, $M=12$, $N_t=64$, $K=4$, $N_{\mathrm{RF}}=8$, this yields $\approx 3.5 \times 10^7$ FLOPs.
\end{theorem}

\begin{proof}
The outer loop evaluates $|\rho_{\mathrm{grid}}|=11$ values. For each 
$\rho$, the five inner steps contribute: Step~1 (GEVD) 
$\mathcal{O}(MN_t^3)$, Step~2 (quantization) $\mathcal{O}(MN_tN_{\mathrm{RF}})$, 
Step~3 (digital BF) $\mathcal{O}(MKN_tN_{\mathrm{RF}} + MK^3)$, 
 Step~4 (AN design) 
$\mathcal{O}(MN_{\mathrm{RF}}^3)$ Step~5 (clustering) $\mathcal{O}(MK\log M)$ ~\cite{golub2013matrix}. Since 
$N_{\mathrm{RF}} \ll N_t$ and $K \ll N_t$, Step~1 dominates, 
yielding $\mathcal{O}(|\rho_{\mathrm{grid}}| \cdot MN_t^3)$.
\end{proof}

\subsection{Algorithm Summary}

Table~\ref{tab:algorithm_summary} summarizes the key characteristics of the proposed sequential algorithm.

\begin{table}[t]
\centering
\caption{Algorithm Characteristics and Performance}
\label{tab:algorithm_summary}
\begin{tabular}{@{}lll@{}}
\toprule
\textbf{Step} & \textbf{Method} & \textbf{Complexity} \\ \midrule
1. Analog BF & GEVD & $\mathcal{O}(MN_t^3)$ \\
2. Quantization & Nearest-neighbor & $\mathcal{O}(MN_tN_{\mathrm{RF}})$ \\
3. Digital BF & RZF + secrecy penalty & $\mathcal{O}(MKN_tN_{\mathrm{RF}})$ \\
4. AN design  & Two-stage SVD    & $\mathcal{O}(MN_{\mathrm{RF}}^3)$ \\
5. Clustering & Greedy selection & $\mathcal{O}(MK\log M)$ \\
\midrule
\textbf{Total (per $\rho$)} & \textbf{One-shot} & $\bm{\mathcal{O}(MN_t^3)}$ \\
\textbf{Outer loop} & \textbf{Grid search} & $\bm{11}$ \textbf{iterations} \\
\textbf{Overall} & \textbf{Non-iterative} & $\bm{\mathcal{O}(10^7)}$ \textbf{FLOPs} \\
\bottomrule
\end{tabular}
\end{table}
\vspace{-2.5mm}
\section{Numerical Results}
\label{sec:results}

We evaluate the proposed algorithm through Monte Carlo simulations 
employing the Saleh-Valenzuela channel model~\cite{heath2016overview} 
for 28~GHz mmWave propagation with $N_{\mathrm{cl}}=5$ clusters, 
$N_{\mathrm{ray}}=10$ rays per cluster, $10^\circ$ intra-cluster angular spread, and cluster centers uniformly distributed over $[-\pi/3, \pi/3]$. Large-scale fading follows 
$\beta_{mk} = \mathrm{PL}(d_{mk}) \cdot 10^{\psi_{mk}/10}$, where 
$\mathrm{PL}(d_{mk})$ is the 28~GHz urban microcell path loss 
model~\cite{akdeniz2014millimeter} and $\psi_{mk} \sim 
\mathcal{N}(0, 8^2)$~dB is log-normal shadowing~\cite{akdeniz2014millimeter}. 
APs, users, and eavesdroppers are deployed over a $200\times200$~m$^2$ 
simulation area with minimum 10~m AP-to-node separation.
Default system parameters include $M=16$ access points with $N_t=64$ antennas each serving $K=4$ users 
in the presence of $E=3$ eavesdroppers (all single-antenna), SNR$=20$~dB, adaptive clustering with $N_{\min}=2$ and $N_{\max}=10$, 
$N_b=3$-bit phase shifters, and secrecy penalty $\lambda_{\text{sec}}=0.2$ unless 
otherwise specified. Baselines include MRT (no AN injection) and fully-digital RZF 
($N_{\mathrm{RF}}=64$) with fixed AN ratio $\rho_{\text{AN}}=0.2$, serving as performance upper bounds for the proposed hybrid architecture. All results are averaged over 1000 channel realizations.

\begin{figure*}[!t]
\centering
\includegraphics[width=\linewidth]{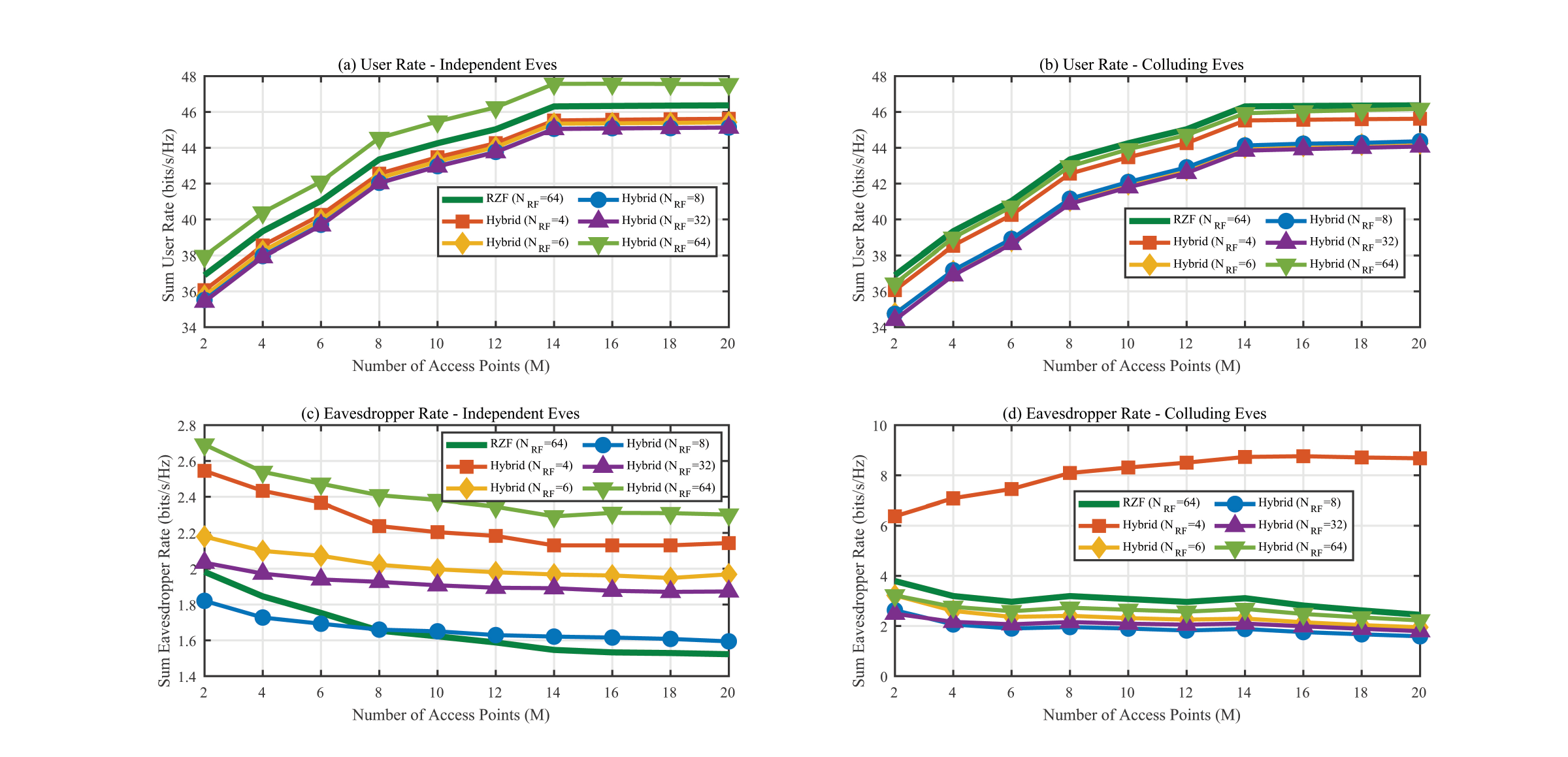}
\caption{Network density scaling: sum secrecy rate versus number of access points 
($M=2$ to $20$) for four RF chain configurations under (a) User Rate - Independent Eves, (b) User Rate - Colluding Eves, (c) Eavesdropper Rate - Independent Eves, and (d) Eavesdropper Rate - Colluding Eves.}
\label{fig:network_density}
\end{figure*}

Figure~\ref{fig:network_density} examines sum 
secrecy rate scaling from $M=2$ to $M=20$ access points, comparing 
$N_{\mathrm{RF}} \in \{4, 6, 8, 32, 64\}$ under independent and colluding eavesdropper 
scenarios. All configurations achieve 48--54\% rate improvement from $M=2$ to $M=20$, 
confirming cell-free macro-diversity gains persist across hybrid constraints. At 
$M=16$, the fully-digital RZF baseline attains 43.5~bits/s/Hz (colluding), 
establishing the performance upper bound. Performance saturates at $M \geq 14$ due 
to the adaptive clustering constraint ($N_{\max}=10$ APs per user).

The $N_{\mathrm{RF}}=K+2=6$ configuration achieves 95--97\% efficiency at $M=16$ with optimized AN, while $N_{\mathrm{RF}}=K+4=8$ 
attains 97--99\%. The marginal 1.2\% gain requires 33\% additional 
hardware cost, establishing $N_{\mathrm{RF}}=K+2$ as the empirically sufficient tradeoff. This 
configuration enables minimal AN injection in the $(N_{\mathrm{RF}}-K)$-dimensional 
null space while avoiding power dilution. Optimized AN allocation yields 3--4\% 
secrecy improvement in colluding scenarios where eavesdroppers employ MMSE 
processing, compared to 1.5--2.5\% against independent eavesdroppers. Critically, 
$N_{\mathrm{RF}}=4=K$ configurations cannot inject AN due to lack of null space, 
resulting in 10--12\% efficiency loss.

\begin{figure*}[!t]
\centering
\includegraphics[width=0.9\linewidth]{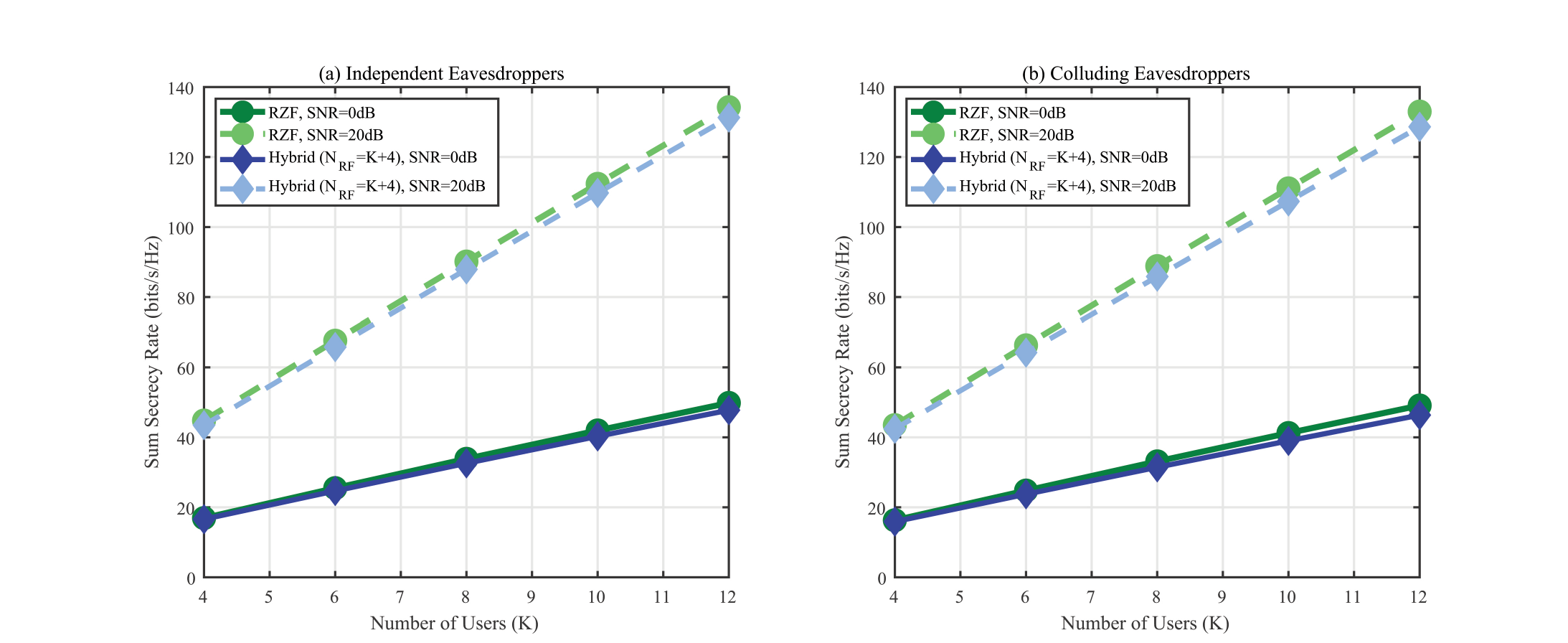}
\caption{User scalability analysis: sum secrecy rate versus number of users 
($K=4$ to $12$) under SNR$=0$~dB (noise-limited) and SNR$=20$~dB 
(interference-limited) regimes.}
\label{fig:user_scalability}
\end{figure*}

Figure~\ref{fig:user_scalability} 
validates scalability from $K=4$ to $K=12$ users under two SNR regimes, comparing 
the proposed hybrid architecture ($N_{\mathrm{RF}}=K+4$) against fully-digital RZF. 
Both methods exhibit near-linear scaling from 16~bits/s/Hz at $K=4$ (SNR$=0$~dB) 
to 134~bits/s/Hz at $K=12$ (SNR$=20$~dB), demonstrating effective spatial 
multiplexing with stable per-user rates of $\sim$10.5--11.0~bits/s/Hz. At $K=12$, 
the hybrid architecture achieves 131.3~bits/s/Hz (independent, SNR$=20$~dB) 
compared to RZF's 134.3~bits/s/Hz, representing 97.8\% efficiency with only 16 RF 
chains versus 64 for RZF a 75\% hardware reduction.

The proposed architecture maintains 95--98\% efficiency across both noise-limited 
(0~dB) and interference-limited (20~dB) regimes, with efficiency improving by 
2--3\% at higher SNR. The absolute rate gap between RZF and hybrid remains nearly 
constant at $\sim$2--3~bits/s/Hz across both SNR regimes, indicating that RF chain 
constraints impose fixed capacity penalties independent of power level. An 
intriguing observation is the reduced impact of eavesdropper collusion as user 
density increases: at $K=4$ and SNR$=20$~dB, colluding eavesdroppers impose 13\% 
degradation; at $K=12$, this reduces to only 3\%. This arises from favorable 
user-to-eavesdropper ratio scaling ($E/K$ reduces from 0.75 to 0.25), where 
$K \gg E$ overwhelms MMSE processing capabilities.

\begin{figure}[t]
\centering
\includegraphics[width=0.9\linewidth]{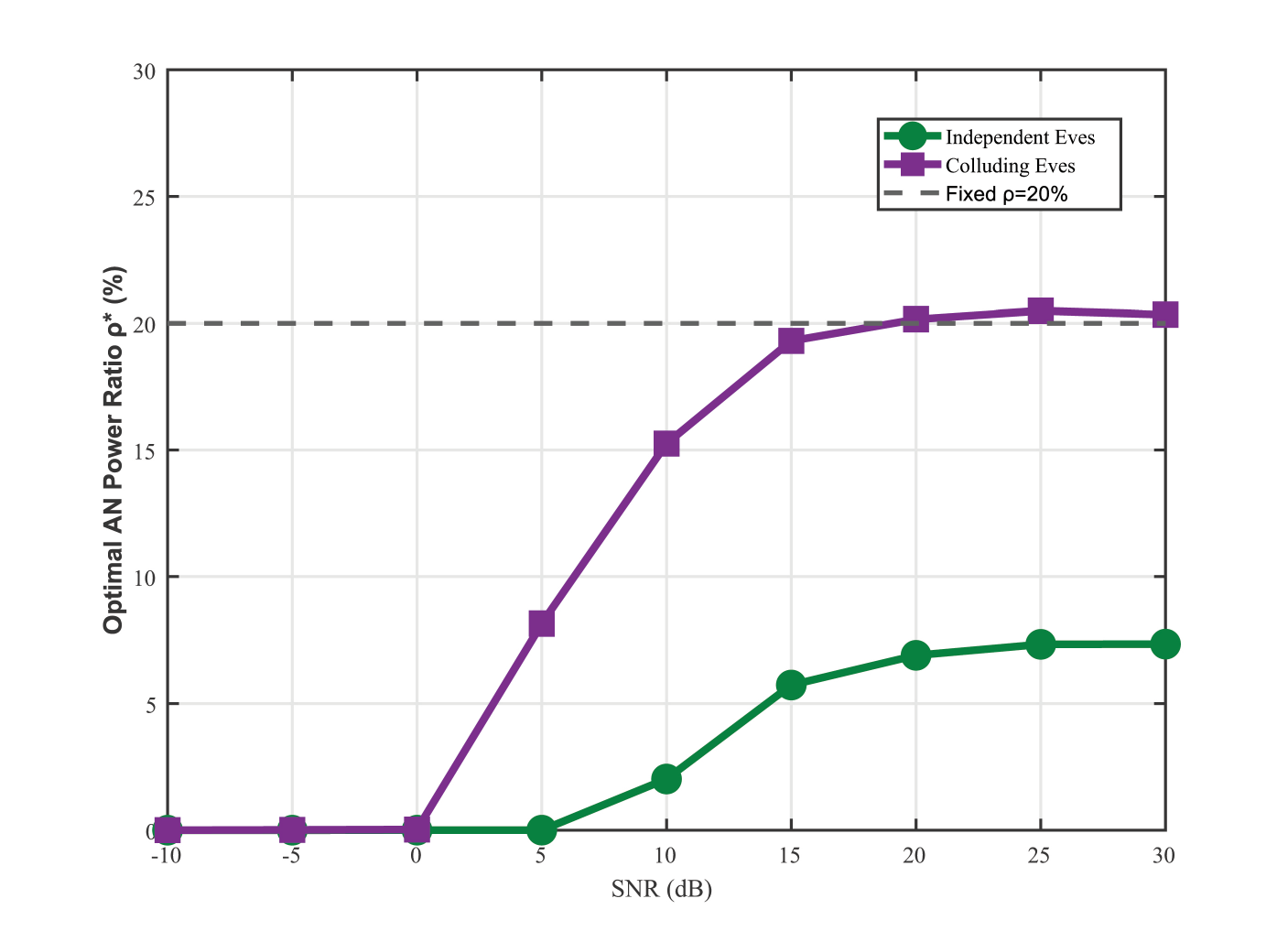}
\caption{Optimal AN power ratio $\rho^*_{\text{AN}}$ versus SNR 
for independent and colluding eavesdropper scenarios.}
\label{fig:optimal_rho}
\end{figure}

\begin{figure*}[!t]
\centering
\includegraphics[width=0.9\linewidth]{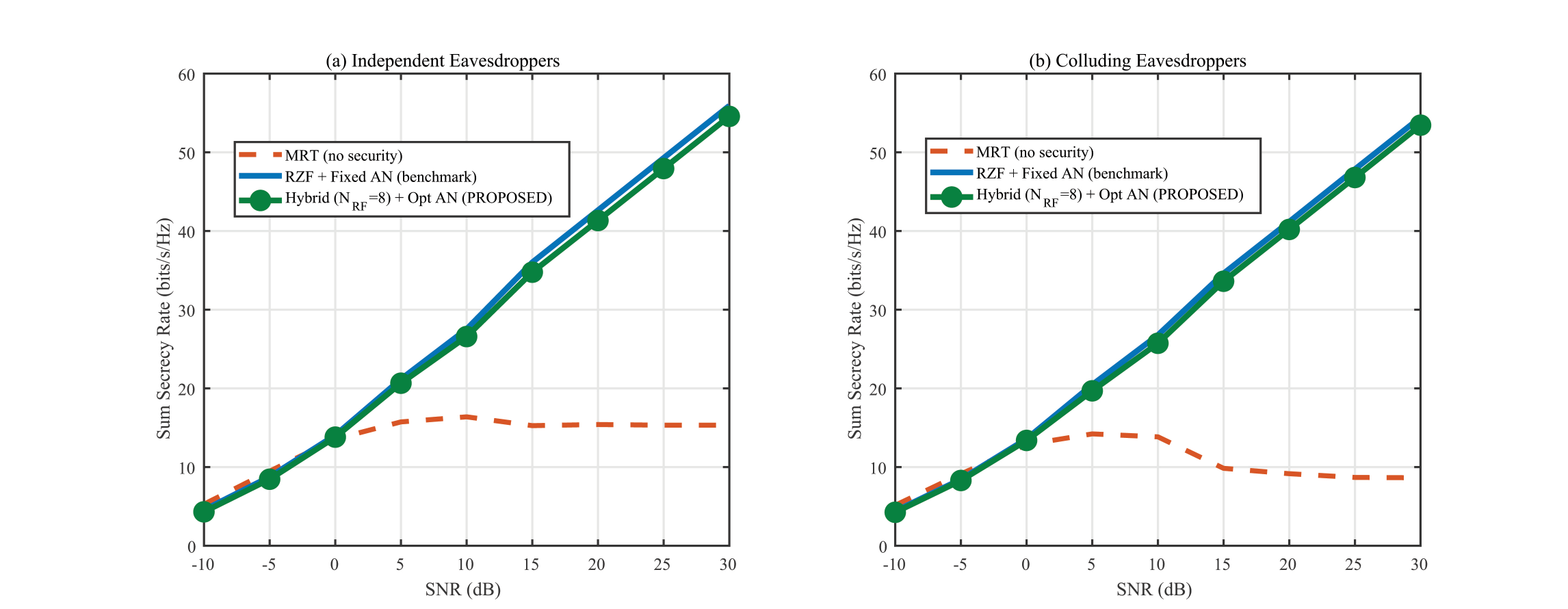}
\caption{Sum secrecy rate versus SNR (--10~dB to 30~dB) comparing proposed hybrid 
method, RZF, and MRT baselines under independent and colluding scenarios.}
\label{fig:snr_comparison}
\end{figure*}

Figures~\ref{fig:optimal_rho} and~\ref{fig:snr_comparison} examine performance 
across SNR regimes from --10~dB to 30~dB. The proposed method maintains 95--99\% 
efficiency relative to RZF across the entire range, with efficiency increasing 
from 95\% at low SNR to 99\% at high SNR under colluding scenarios. At practical operating points (SNR$=15$--25~dB), the hybrid method achieves $34$--47~bits/s/Hz (colluding) compared to RZF's $35$--48~bits/s/Hz, representing absolute gaps of only $1$--2~bits/s/Hz despite 87.5\% fewer RF chains. Against independent eavesdroppers, MRT plateaus at $\approx 15$--16~bits/s/Hz above SNR$=10$~dB, while under colluding threats it peaks near SNR$=5$~dB and declines to $\approx 9$~bits/s/Hz at SNR$=30$~dB. RZF and hybrid sustain $34$--48~bits/s/Hz across SNR$=15$--25~dB, confirming that unprotected beamforming fails against sophisticated colluding threats at high SNR.

Figure~\ref{fig:optimal_rho} reveals that $\rho^*_{\text{AN}}$ depends
strongly on SNR and eavesdropper cooperation. At low SNR ($\leq 0$~dB),
both threat models require negligible AN ($\rho^* \approx 0$\%), as thermal
noise already limits eavesdropper reception. As SNR increases, the models
diverge: independent eavesdroppers remain suppressed by spatial precoding
alone ($\rho^*$ stabilises at $\approx 5$--7\% above 15~dB), while colluding
eavesdroppers exploit MMSE combining, driving $\rho^*$ from $\approx 8$\% at
SNR$=5$~dB to $\approx 20$\% above SNR$=15$~dB. The fixed baseline
($\rho_{\text{AN}}=0.2$) wastes $\approx 20$\% power at low SNR, tracks the
colluding optimum only above 15~dB, and permanently over-allocates against
independent eavesdroppers where $\rho^*$ never exceeds $7$\%, validating
adaptive $\rho$ optimisation.

\begin{figure*}[!t]
\centering
\includegraphics[width=0.9\linewidth]{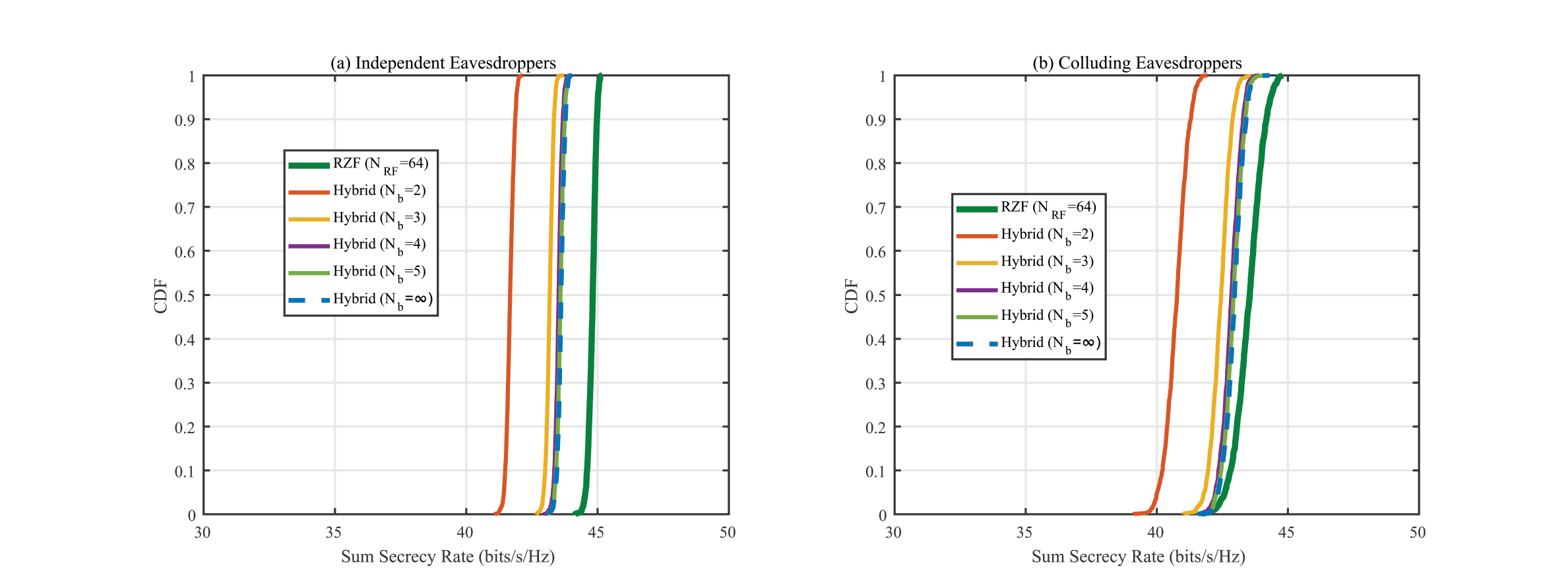}
\caption{Cumulative distribution functions of sum secrecy rates for the proposed hybrid architecture across phase shifter resolutions $N_b \in \{2,3,4,5,\infty\}$ with optimized AN allocation, compared to fully-digital RZF with fixed 
AN ($\rho_{\text{AN}}=0.2$).}
\label{fig:cdf_an_optimization}
\end{figure*}

Figure~\ref{fig:cdf_an_optimization} presents CDFs of sum secrecy rate
over 1000 channel realizations across phase shifter resolutions
$N_b \in \{2,3,4,5,\infty\}$. The results reveal a sharp resolution
threshold. $N_b=2$ (4 quantisation levels) incurs a severe median penalty
of $\approx 11$~bits/s/Hz relative to RZF under both threat models,
rendering 2-bit phase shifters insufficient for practical deployment.
$N_b=3$ (8 levels) closes this gap dramatically, achieving median secrecy
rates of $\approx 43$~bits/s/Hz (independent) and $\approx 42$~bits/s/Hz
(colluding), within $\approx 1.5$--2~bits/s/Hz of RZF. $N_b \geq 4$ is
virtually indistinguishable from infinite resolution ($N_b=\infty$) and
RZF across the entire CDF, confirming that hardware gains from additional
bits beyond 3 are negligible. These results validate the choice of
$N_b=3$ as the optimal resolution-hardware tradeoff: one additional bit
over the 2-bit threshold eliminates $\approx 85$\% of the quantisation
penalty at modest increase in circuit complexity.

Collectively, these results validate the 
feasibility of secure, hardware-efficient mmWave 
cell-free massive MIMO for next-generation 
wireless networks.

\section{Conclusion}
\label{sec:conclusion}

This paper demonstrated that physical layer security in cell-free mmWave massive MIMO is achievable with practical hybrid beamforming hardware through GEVD-based analog-domain optimization. With only $N_{\mathrm{RF}}=K+2$ RF chains representing up to 90.6\% hardware reduction ~\cite{heath2016overview}, the proposed method achieves 95--99\% of fully-digital security performance, suggesting that security can emerge from algorithmic 
intelligence in the RF domain rather than excessive 
hardware scaling.

Against worst-case colluding eavesdroppers 
with MMSE processing, adaptive AN allocation reveals a critical regime dependence: against 
independent eavesdroppers, spatial precoding alone suffices with 
$\rho^* \leq 7$\%, while colluding MMSE-capable adversaries require 
15--20\% AN power at medium-to-high SNR, suppressing eavesdropper 
rates by up to 50--70\%.
Three-bit phase shifters attain 95--98\% of infinite-resolution performance, confirming practical hardware sufficiency.
Results are established under perfect eavesdropper CSI, representing a theoretical upper bound. Future directions include imperfect eavesdropper 
CSI, wideband beam squint, and RIS integration. This work provides a viable path toward ubiquitous secure 
connectivity in 5G-Advanced and 6G systems with practical hardware constraints.


\begin{thebibliography}{99}

\bibitem{rappaport2013millimeter}
T. S. Rappaport et al.,
``Millimeter wave mobile communications for 5G cellular: It will work!''
\textit{IEEE Access}, vol.~1, pp.~335--349, 2013.

\bibitem{boccardi2014five}
F. Boccardi, R. W. Heath, Jr., A. Lozano, T. L. Marzetta, and P. Popovski,
``Five disruptive technology directions for 5G,''
\textit{IEEE Commun. Mag.}, vol.~52, no.~2, pp.~74--80, Feb. 2014.

\bibitem{roh2014millimeter}
W. Roh et al.,
``Millimeter-wave beamforming as an enabling technology for 5G cellular
communications: Theoretical feasibility and prototype results,''
\textit{IEEE Commun. Mag.}, vol.~52, no.~2, pp.~106--113, Feb. 2014.

\bibitem{rappaport2017overview}
T. S. Rappaport, Y. Xing, G. R. MacCartney, A. F. Molisch,
E. Mellios, and J. Zhang,
``Overview of millimeter wave communications for fifth-generation (5G)
wireless networks---With a focus on propagation models,''
\textit{IEEE Trans. Antennas Propag.}, vol.~65, no.~12,
pp.~6213--6230, Dec. 2017.

\bibitem{ngo2017cell}
H. Q. Ngo, A. Ashikhmin, H. Yang, E. G. Larsson, and T. L. Marzetta,
``Cell-free massive MIMO versus small cells,''
\textit{IEEE Trans. Wireless Commun.}, vol.~16, no.~3,
pp.~1834--1850, Mar. 2017.

\bibitem{interdonato2019ubiquitous}
G. Interdonato, E. Bj\"{o}rnson, H. Q. Ngo, P. Frenger, and E. G. Larsson,
``Ubiquitous cell-free massive MIMO communications,''
\textit{EURASIP J. Wireless Commun. Netw.}, vol.~2019, no.~1,
pp.~1--13, Aug. 2019.

\bibitem{chen2023energy}
S. Chen, J. Zhang, E. Bj\"{o}rnson, \"{O}. T. Demir, and B. Ai,
``Energy-efficient cell-free massive MIMO through sparse large-scale
fading processing,''
\textit{IEEE Trans. Wireless Commun.}, vol.~22, no.~12,
pp.~9374--9389, Dec. 2023.

\bibitem{buzzi2019user}
S. Buzzi and C. D'Andrea,
``User-centric communications versus cell-free massive MIMO for 5G
cellular networks,''
in \textit{Proc. 21st Int. ITG Workshop Smart Antennas (WSA)},
Berlin, Germany, Mar. 2017, pp.~1--6.

\bibitem{kamiwatari2025impact}
S. Kamiwatari, S. Fukue, M. Ito, and I. Kanno,
``Impact of sub-array configuration on spectral efficiency of cell-free
massive MIMO with hybrid beamforming in FR3,''
\textit{IEICE Trans. Commun.}, vol.~E108-B, no.~10,
pp.~1217--1227, 2025.

\bibitem{rangan2014millimeter}
S. Rangan, T. S. Rappaport, and E. Erkip,
``Millimeter-wave cellular wireless networks: Potentials and challenges,''
\textit{Proc. IEEE}, vol.~102, no.~3, pp.~366--385, Mar. 2014.

\bibitem{rusek2012scaling}
F. Rusek et al.,
``Scaling up MIMO: Opportunities and challenges with very large arrays,''
\textit{IEEE Signal Process. Mag.}, vol.~30, no.~1, pp.~40--60,
Jan. 2013.

\bibitem{heath2016overview}
R. W. Heath, Jr., N. Gonz\'{a}lez-Prelcic, S. Rangan, W. Roh, and
A. M. Sayeed,
``An overview of signal processing techniques for millimeter wave MIMO
systems,''
\textit{IEEE J. Sel. Topics Signal Process.}, vol.~10, no.~3,
pp.~436--453, Apr. 2016.

\bibitem{sohrabi2016hybrid}
F. Sohrabi and W. Yu,
``Hybrid digital and analog beamforming design for large-scale antenna
arrays,''
\textit{IEEE J. Sel. Topics Signal Process.}, vol.~10, no.~3,
pp.~501--513, Apr. 2016.

\bibitem{yu2016alternating}
X. Yu, J.-C. Shen, J. Zhang, and K. B. Letaief,
``Alternating minimization algorithms for hybrid precoding in millimeter
wave MIMO systems,''
\textit{IEEE J. Sel. Topics Signal Process.}, vol.~10, no.~3,
pp.~485--500, Apr. 2016.

\bibitem{mendez2016hybrid}
R. M\'{e}ndez-Rial, C. Rusu, N. Gonz\'{a}lez-Prelcic,
A. Alkhateeb, and R. W. Heath, Jr.,
``Hybrid MIMO architectures for millimeter wave communications: Phase
shifters or switches?''
\textit{IEEE Access}, vol.~4, pp.~247--267, 2016.

\bibitem{femenias2021wideband}
G. Femenias and F. Riera-Palou,
``Wideband cell-free mmWave massive MIMO-OFDM: Beam squint-aware channel
covariance-based hybrid beamforming,''
\textit{IEEE Trans. Wireless Commun.}, vol.~21, no.~7,
pp.~4695--4710, July 2022.

\bibitem{kamiwatari2024rf}
S. Kamiwatari, I. Kanno, T. Hayashi, and Y. Amano,
``RF chain-wise clustering schemes for millimeter wave cell-free massive
MIMO with centralized hybrid beamforming,''
\textit{IEEE Access}, vol.~12, pp.~19682--19693, 2024.

\bibitem{zheng2023energy}
Y. He, M. Shen, R. Wang, and X. Liu,
``Energy efficient hybrid precoder for cell-free wideband mmWave massive
MIMO systems,''
\textit{IEEE Commun. Lett.}, vol.~27, no.~9, pp.~2491--2495,
Sept. 2023.

\bibitem{nguyen2022hybrid}
N. Song and T. Yang,
``Distributed hybrid beamforming for mmWave cell-free massive MIMO,''
in \textit{Proc. IEEE Int. Conf. Acoustics, Speech Signal Process.
(ICASSP)}, Singapore, May 2022, pp.~5373--5377.

\bibitem{saad2024energy}
S. Saad and A. Almamori,
``Energy efficiency optimization of cell-free massive MIMO with zero forcing precoding,''
\textit{Wireless Personal Communications}, vol.~138, no.~1,
pp.~387--408, 2024.

\bibitem{stallings1995network}
W. Stallings,
\textit{Network and Internetwork Security: Principles and Practice}.
Englewood Cliffs, NJ, USA: Prentice-Hall, 1995.

\bibitem{wyner1975wire}
A. D. Wyner,
``The wire-tap channel,''
\textit{Bell Syst. Tech. J.}, vol.~54, no.~8, pp.~1355--1387,
Oct. 1975.

\bibitem{abbas2017survey}
M. A. Abbas and J.-P. Hong,
``Survey on physical layer security in downlink networks,''
\textit{J. Inf. Commun. Converg. Eng.}, vol.~15, no.~1,
pp.~14--20, 2017.

\bibitem{abbas2019secure}
M. A. Abbas, H. Song, and J.-P. Hong,
``Secure wireless communications in broadcast channels with confidential messages,''
\textit{IEEE Access}, vol.~7,
pp.~170525--170533, 2019.

\bibitem{khisti2010secure}
A. Khisti and G. W. Wornell,
``Secure transmission with multiple antennas---Part II: The MIMOME
wiretap channel,''
\textit{IEEE Trans. Inf. Theory}, vol.~56, no.~11, pp.~5515--5532,
Nov. 2010.

\bibitem{oggier2011secrecy}
F. Oggier and B. Hassibi,
``The secrecy capacity of the MIMO wiretap channel,''
\textit{IEEE Trans. Inf. Theory}, vol.~57, no.~8, pp.~4961--4972,
Aug. 2011.

\bibitem{abbas2025enhanced}
M. A. Abbas, A. N. Almamori, A. J. Lafta, and A. H. Sahar,
``Enhanced spectral efficiency in RIS-assisted MIMO systems through
joint precoding and RIS configuration,''
\textit{IEEE Access}, 2025.

\bibitem{goel2008guaranteeing}
S. Goel and R. Negi,
``Guaranteeing secrecy using artificial noise,''
\textit{IEEE Trans. Wireless Commun.}, vol.~7, no.~6,
pp.~2180--2189, June 2008.

\bibitem{dong2009improving}
L. Dong, Z. Han, A. P. Petropulu, and H. V. Poor,
``Improving wireless physical layer security via cooperating relays,''
\textit{IEEE Trans. Signal Process.}, vol.~58, no.~3,
pp.~1875--1888, Mar. 2010.

\bibitem{tubail2023physical}
D. A. Tubail, M. Alsmadi, and S. Ikki,
``Physical layer security in downlink of cell-free massive MIMO with
imperfect CSI,''
\textit{IEEE Trans. Inf. Forensics Security}, vol.~18,
pp.~2945--2960, 2023.

\bibitem{jiang2023secrecy}
Y. Jiang and Y. Zou,
``Secrecy energy efficiency maximization for multi-user
multi-eavesdropper cell-free massive MIMO networks,''
\textit{IEEE Trans. Veh. Technol.}, vol.~72, no.~5,
pp.~6009--6022, May 2023.

\bibitem{tian2019secure}
X. Tian, Z. Wang, H. Li, M. Li, and Z. Sun,
``Secure hybrid beamforming with low-resolution phase shifters in mmWave
MIMO systems,''
in \textit{Proc. IEEE Global Commun. Conf. (GLOBECOM)},
Waikoloa, HI, USA, Dec. 2019, pp.~1--6.

\bibitem{tian2024secure}
X. Tian, H. Li, W. Feng, Y. Shi, and N. Ge,
``Secure RIS-assisted hybrid beamforming design with low-resolution
phase shifters,''
\textit{IEEE Trans. Wireless Commun.}, vol.~23, no.~7,
pp.~7346--7361, July 2024.

\bibitem{zhou2012pilot}
X. Zhou, B. Maham, and A. Hjorungnes,
``Pilot contamination for active eavesdropping,''
\textit{IEEE Trans. Wireless Commun.}, vol.~11, no.~3,
pp.~903--907, Mar. 2012.

\bibitem{tugnait2018pilot}
J. K. Tugnait,
``Pilot spoofing attack detection and countermeasure,''
\textit{IEEE Trans. Commun.}, vol.~66, no.~5, pp.~2093--2106,
May 2018.

\bibitem{liu2022integrated}
F. Liu et al.,
``Integrated sensing and communications: Toward dual-functional wireless
networks for 6G and beyond,''
\textit{IEEE J. Sel. Areas Commun.}, vol.~40, no.~6,
pp.~1728--1767, June 2022.

\bibitem{su2024sensing}
N. Su, F. Liu, and C. Masouros,
``Sensing-assisted eavesdropper estimation: An ISAC breakthrough in
physical layer security,''
\textit{IEEE Trans. Wireless Commun.}, vol.~23, no.~4,
pp.~3162--3174, Apr. 2024.

\bibitem{bjornson2017massive}
E. Bj\"{o}rnson, J. Hoydis, and L. Sanguinetti,
``Massive MIMO networks: Spectral, energy, and hardware efficiency,''
\textit{Found. Trends Signal Process.}, vol.~11, no.~3--4,
pp.~154--655, 2017.

\bibitem{akdeniz2014millimeter}
M. R. Akdeniz et al.,
``Millimeter wave channel modeling and cellular capacity evaluation,''
\textit{IEEE J. Sel. Areas Commun.}, vol.~32, no.~6,
pp.~1164--1179, June 2014.

\bibitem{uwaechia2020comprehensive}
A. N. Uwaechia and N. M. Mahyuddin,
``A comprehensive survey on millimeter wave communications for
fifth-generation wireless networks: Feasibility and challenges,''
\textit{IEEE Access}, vol.~8, pp.~62367--62414, 2020.

\bibitem{tse2005fundamentals}
D. Tse and P. Viswanath,
\textit{Fundamentals of Wireless Communication}.
Cambridge, U.K.: Cambridge Univ. Press, 2005.

\bibitem{garey1979computers}
M. R. Garey and D. S. Johnson,
``Computers and Intractability: A Guide to the Theory of
NP-Completeness,''
New York, NY, USA: W. H. Freeman, 1979.

\bibitem{golub2013matrix}
G. H. Golub and C. F. Van Loan,
``Matrix Computations,'' 4th ed.
Baltimore, MD, USA: Johns Hopkins Univ. Press, 2013.

\end{thebibliography}
\end{document}